\documentclass[aps,prd,10pt,twocolumn,superscriptaddress,nofootinbib,floatfix]{revtex4-2}
\usepackage{amsmath,amssymb,bm,graphicx,booktabs,hyperref}
\hypersetup{hidelinks}
\newcommand{\Mc}{M_{\rm c}}

\newcommand{\mphi}{m_\phi}
\newcommand{\Wb}{W_\bullet}
\newcommand{\rc}{\rho_{\rm c}}
\newcommand{\wM}{\hat\omega_{M}}
\newcommand{\wQ}{\hat\omega_{Q}}
\newcommand{\wdip}{\hat\omega_{\rm d}}
\makeatletter
\@namedef{r@ext-app:pinledger}{{8}{7}{}{}{}}
\@namedef{r@ext-eq:H}{{S7}{1}{}{}{}}
\@namedef{r@ext-eq:Lpm}{{S9}{2}{}{}{}}
\@namedef{r@ext-eq:centralamplification}{{S26}{6}{}{}{}}
\@namedef{r@ext-eq:dipresolvent}{{S17}{4}{}{}{}}
\@namedef{r@ext-eq:ritzgap}{{S14}{4}{}{}{}}
\@namedef{r@ext-eq:tidalspectral}{{S24}{6}{}{}{}}
\@namedef{r@ext-tab:chaika}{{S2}{10}{}{}{}}
\makeatother

\begin{document}
\lefthyphenmin=2
\righthyphenmin=2
\title{Collective modes and tidal response of a self-interacting\texorpdfstring{\\}{ }ultralight-dark-matter core around a fixed black hole}
\author{Manan Nigam}
\email{manannigam07@gmail.com}
\affiliation{Department of Physics, Indian Institute of Technology Indore, Simrol, Indore 453552, India}
\author{Subhendu Rakshit}
\email{rakshit@iiti.ac.in}
\affiliation{Department of Physics, Indian Institute of Technology Indore, Simrol, Indore 453552, India}

\date{December 2026}
\begin{abstract}
Contact repulsion stiffens the breathing motion of an ultralight-dark-matter core more strongly than its quadrupolar deformation. We show how a central black hole (BH), by compressing the core, can reverse the order of these two frequencies. For trial deformations of the equilibrium, the crossing occurs at $U=T$, where $U$ and $T$ are the contact and kinetic energies. Radial readjustment of the modes shifts the crossing to $U/T\simeq1.32$ at dimensionless coupling $\kappa=300$ and BH-to-core mass ratio $0.0570\pm0.0002$ (a conservative numerical bracket). On a spherical background the crossing survives linear BH recoil, by the dipole selection rule also found by Chaika et al. We also derive a finite-pinning upper bound on the dipole frequency in terms of the central density. In the noninteracting Coulomb limit the exact squared frequency approaches $27/256$ of this bound. For the forced quadrupole, the total tidal oscillator strength equals the core inertia and its spectral mean squared frequency equals the trial quadrupole frequency squared. These relations bound the static susceptibility and give the spectral form of the dynamical response. The static response remains smooth through the crossing: a quadrupolar tide drives the shape modes.
\end{abstract}
\maketitle

\section{Introduction}

If dark matter consists of ultralight bosons, wave effects can become important on galactic scales \cite{Hui2017,Hu2000}. Cosmological simulations of noninteracting ultralight dark matter (ULDM) show that a central solitonic core can form inside a more extended halo \cite{Schive2014}. Gravitational relaxation provides a mechanism for the formation of a self-gravitating condensate \cite{Levkov2018}. In the absence of particle self-interactions, the core is supported against gravitational contraction by quantum pressure arising from wave dispersion, the tendency of a localized wave packet to spread.

A repulsive contact interaction offers another source of support. Though this interaction may be extraordinarily weak at the particle level, its mean-field energy is enhanced by the large occupation of the core \cite{Salasnich2025,ChavezNambo2024,Chakrabarti2022,DaveGoswami2023,GalazoGarcia2024}. Lyman-$\alpha$ constraints on free, all-dark-matter models motivate care in choosing the mass range \cite{Irsic2017,Kobayashi2017,Rogers2021}. A repulsive interaction changes the cosmology as well as the core, and is not by itself a way of evading those bounds.

An equilibrium gravitational measurement constrains the mass distribution, but does not directly separate the forces that support it. The frequencies of coherent oscillations depend separately on quantum pressure, gravity and particle repulsion. Thus two cores of the same size can have different spectra.

A central black hole changes this balance by compressing the core. Consider a spherical contraction and an elongation into an ellipsoid at fixed volume. Contact repulsion raises the energy of contraction but leaves the contact energy unchanged under the prescribed shape deformation. By compressing the equilibrium, central attraction changes the relative importance of contact repulsion and quantum pressure. It can thereby raise the breathing frequency relative to the quadrupole and reverse their ordering. It also lifts the translational zero mode of an isolated core.

Sum rules, linear perturbation theory and time evolution have been used to study isolated self-gravitating condensates \cite{Salasnich2025,ChavezNambo2024,Chan2023,Giovanazzi2001,Ghosh2002,Asakawa2024,Kain2021,Chavanis2011,ChavanisDelfini2011,Indjin2024,LunaZagorac2022}. The isolated-core breathing--quadrupole reversal follows from the kinetic- and interaction-dominated limits of Ref.~\cite{Giovanazzi2001}; Salasnich and Yakimenko~\cite{Salasnich2025} obtained the self-consistent Bogoliubov--de Gennes (BdG) spectrum of a repulsive core. Chavanis~\cite{Chavanis2019} derived the virial relation, radial pulsation estimate and Thomas--Fermi equilibrium for a self-gravitating condensate with a central BH. Studies of BH-bound cores and external perturbers have addressed equilibria, backreaction and collective excitation \cite{Davies2020,Chakrabarti2022,Annulli2020,Kadota2024,Banik2026,AlvarezRios2026,BenAmotz2026,Wang2022,Glennon2024,PalomaresChavez2025,Boey2024,Zhang2026}. Chaika \emph{et al.}~\cite{Chaika2026} have recently obtained self-consistent BdG spectra in Plummer and point-mass potentials, including repulsive examples alongside their study of attractive collapse. Their rigid-displacement pinning law, reduced-mass correction and linear recoil result agree with our independent derivation; that work does not address the crossing between the two fundamentals, its displacement by the BH, the finite-pinning inequality or the tidal response.

Tidal deformation and disruption of ULDM solitons have been studied in Refs.~\cite{Du2018,Glennon2022}. The gravitational response of Newtonian boson stars to moving masses was studied in Ref.~\cite{Annulli2020}; tidal deformabilities of relativistic boson stars and the tidal response of BH-dominated scalar clouds were calculated in Refs.~\cite{Sennett2017,Cardoso2017Tides,Arana2025,Boskovic2026}. We use the spectral and sum-rule methods familiar from stellar and many-body physics \cite{Passamonti2021,Dalfovo1992,Biasioli1998}.

Our central result is the displacement of the fundamental breathing--quadrupole crossing by the BH. The virial relation exposes the competition of restoring energies, while the linearized field equations reveal how radial redistribution shifts the crossing. Independently, the translation identity bounds the dipole frequency at finite BH mass. We then connect the spectrum to gravitational response: the core inertia fixes the total quadrupolar oscillator strength, and the trial motion fixes its mean squared frequency. These identities constrain the tidal susceptibility. Numerical BdG solutions locate the crossing and test the analytical predictions.

We consider a formed core in the Newtonian field of a fixed BH, neglecting absorption at the horizon and the associated depletion and damping. The breathing and quadrupole sectors are unaffected by linear recoil on the same spherical equilibrium.

\section{A self-repulsive core in the gravitational field of a black hole}\label{sec:model}

The core, boson and BH masses are denoted by $M_c$, $m_\phi$ and $M_\bullet$, respectively. We retain $\hbar$ and $c$ explicitly in physical quantities, and quote particle masses through their rest energy $m_\phi c^2$ in electronvolts (eV). We use a nonrelativistic condensate field $\psi(\mathbf x,t)$, with $|\psi|^2$ the particle number density, and a repulsive contact coupling $g\geq0$. Here $\mathbf x$ and $t$ are physical position and time, $r=|\mathbf x|$ is the physical radius in the following two equations, $\Phi$ is the gravitational potential of the core, $G$ is Newton's constant, and $\hbar$ is the reduced Planck constant; $c$ denotes the speed of light. With the BH fixed at the origin, the Gross--Pitaevskii--Poisson (GPP) equations read
\begin{align}
i\hbar\partial_t\psi&=\left[-\frac{\hbar^2\nabla^2}{2m_\phi}
+m_\phi\Phi-\frac{GM_\bullet m_\phi}{r}+g|\psi|^2\right]\psi,\\
\nabla^2\Phi&=4\pi Gm_\phi|\psi|^2,\qquad
m_\phi\int|\psi|^2d^3x=M_c .
\end{align}
The core's gravitational potential $\Phi$ follows its evolving density; the BH potential is fixed. Balancing the kinetic energy of localization against self-gravity defines a length and a time,
\begin{equation}
L_0=\frac{\hbar^2}{GM_cm_\phi^2},\qquad T_0=\frac{m_\phi L_0^2}{\hbar}.
\end{equation}
With $\hat{\mathbf x}=\mathbf x/L_0$, $\hat t=t/T_0$, $\hat\psi=(m_\phi L_0^3/M_c)^{1/2}\psi$ and $\hat\Phi=m_\phi^2L_0^2\Phi/\hbar^2$, let $\hat r=|\hat{\mathbf x}|$ and $\hat\nabla$ denote the gradient in the scaled coordinates. The equations become, with BH-to-core mass ratio $\beta$ and dimensionless contact coupling $\kappa$ (their expressions in physical parameters follow),
\begin{align}
i\partial_{\hat t}\hat\psi&=\left[-\tfrac12\hat\nabla^2+\hat\Phi
-\frac{\beta}{\hat r}+\kappa|\hat\psi|^2\right]\hat\psi,\label{eq:gpp}\\
\hat\nabla^2\hat\Phi&=4\pi|\hat\psi|^2,\qquad\int |\hat\psi|^2d^3\hat x=1 ,
\end{align}
where
\begin{equation}
\beta=\frac{M_\bullet}{M_c},\qquad
\kappa=\frac{GgM_c^2m_\phi^2}{\hbar^4}.
\end{equation}
Thus $\beta$ measures the mass ratio, while $\kappa$ measures the strength of the contact interaction in the gravitational units of the core. Appendix~\ref{app:physical} relates $\kappa$ to the microscopic scattering length and quartic coupling. Although $G$ appears in its definition, $\kappa$ does not combine gravity and self-interaction into a single physical force. The $\kappa$ values used here specify controlled Newtonian equilibria, not a universal microscopic coupling or an observationally established halo population.

The physical mass density is $\rho_{\rm phys}=m_\phi|\psi|^2$. For compatibility with the radial equations and figures, hereafter $r$, $\mathbf r$, $\nabla$, $\rho$, $\Phi$ and their perturbations denote dimensionless variables (e.g. $\mathbf r=\hat{\mathbf x}$, $r=r_{\rm phys}/L_0$ with $r_{\rm phys}=|\mathbf x|$, $\rho=|\hat\psi|^2=\rho_{\rm phys}L_0^3/M_c$). We retain hats on $\hat\psi,\hat t,\hat\mu$ (chemical potential), $\hat\omega$ (mode angular frequency) and on the separately defined tidal curvature, frequency and susceptibility. The enclosed core mass at scaled radius $r$ is $M_{\rm enc}(<r)=M_c\int_{|\mathbf r'|<r}\rho(\mathbf r')\,d^3r'$. The half-mass radius $r_{1/2}$ satisfies $M_{\rm enc}(<r_{1/2})=M_c/2$, with physical value $r_{1/2,\rm phys}=L_0r_{1/2}$. Explicitly defined physical scales retain their dimensions, while hats on unit vectors indicate direction rather than nondimensionalization. The same convention applies when quoting numerical values.

Writing $\hat\psi=\sqrt{\rho}e^{iS}$, where $S$ is the condensate phase, gives the dimensionless velocity $\mathbf v=\nabla S$. The force equation, with no hydrodynamic approximation, is
\begin{equation}
\partial_{\hat t}\mathbf v+(\mathbf v\cdot\nabla)\mathbf v
=-\nabla\left(\Phi-\frac{\beta}{r}+\kappa\rho-
\frac{\nabla^2\sqrt\rho}{2\sqrt\rho}\right).
\label{eq:hydro}
\end{equation}
Gravity pulls inward. The contact pressure is $\kappa\rho^2/2$; the last term is the quantum-pressure contribution associated with density gradients. Both are conservative.

We consider spherical, nodeless stationary cores, $\hat\psi=e^{-i\hat\mu\hat t}\phi_0(r)$, where $\hat\mu$ is the dimensionless chemical potential and $\phi_0$ is the real equilibrium field, positive for $r>0$. Its gravitational potential is $\Phi_0$. The stationary radial equation for $q=r\phi_0$ is
\begin{equation}
\hat\mu q=\left[-\frac12\frac{d^2}{dr^2}+\Phi_0(r)
-\frac{\beta}{r}+\frac{\kappa q^2}{r^2}\right]q ,
\label{eq:bg}
\end{equation}
with $4\pi\int q^2dr=1$ and $\Phi_0(r)=-4\pi\int_0^\infty q^2(s)ds/\max(r,s)$, where $s$ is the integration radius. The BH produces a finite cusp in the density, not a divergent wavefunction. The first two coefficients of the expansion are $c_0=\phi_0(0)$ and $c_1$, with $q=c_0r+c_1r^2+\cdots$. Substitution into Eq.~\eqref{eq:bg} gives $c_1=-\beta c_0$, or
\begin{equation}
\phi_0'(0)=-\beta\phi_0(0).\label{eq:cusp}
\end{equation}
A prime denotes differentiation with respect to the radial coordinate unless another argument is specified; derivatives at the origin are taken radially on $r\geq0$. The equilibrium density $\rho_0=\phi_0^2$ has $\rho'_0(0)=-2\beta\rho_0(0)$, whereas the core's own potential has zero slope. The cusp determines the leading correction to the enclosed mass sampled by stars close to the BH. We distinguish the central density of the equilibrium at finite BH mass, $\rho_{\rm b}(0)=\rho_0(0;\kappa,\beta)$, from that of the isolated core, $\rho_{\rm c}(\kappa)=\rho_0(0;\kappa,0)$.

\begin{figure}[tbp]
\centering
\includegraphics[width=0.94\linewidth]{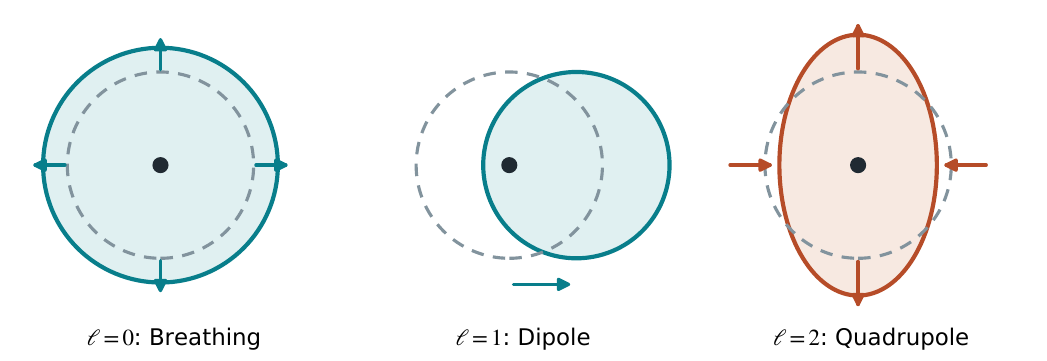}
\caption{Trial motions of a spherical core around a fixed BH, ordered by
angular momentum: breathing ($\ell=0$), dipole ($\ell=1$), and quadrupole
($\ell=2$). Dashed circles show the undeformed reference core; black dots
mark the fixed BH. Arrows indicate the motion. The quadrupole illustration
has axial radius $a$ and transverse radius $b$, with reference radius $R$:
$a/R=1.4$, $b/R=1/\sqrt{1.4}$ and $ab^2=R^3$.}
\label{fig:schematic}
\end{figure}

There are three low-angular-momentum motions of interest (illustrated by the trial deformations in Fig.~\ref{fig:schematic}). For a spherical equilibrium, a perturbation has angular dependence $Y_{\ell m}$, the unit-normalized spherical harmonic of angular momentum $\ell$ and magnetic index $m=-\ell,\ldots,\ell$. We use polar angle $\theta$ and azimuth $\varphi$, with $z=r\cos\theta$. Breathing ($\ell=0$) changes the radial density; the dipole ($\ell=1$) displaces the core relative to the BH; the quadrupole ($\ell=2$) changes its shape. We denote their lowest dimensionless mode frequencies by $\wM,\wdip,\wQ$. The angular sectors are independent at linear order. We study linear stability and the lowest physical mode in these three sectors; their squared frequencies are positive at the sampled parameters except for the isolated translation zero mode.

\section{Restoring forces and collective-mode frequencies}\label{sec:four}

The distinction between compression and shape deformation is the starting point for understanding the spectrum. Each motion has a restoring energy and an associated flow inertia. Prescribed trial motions separate the contributions of the equilibrium energies; the full linearized field equations then reveal how the core relaxes beyond these motions.

We do not claim the BdG formalism itself as a new result. The BdG framework and isolated-core translation zero mode are established in Refs.~\cite{Salasnich2025,ChavezNambo2024,Chan2023}, and the isolated-core sum-rule estimates in Ref.~\cite{Giovanazzi2001}. 

\subsection{Density stiffness and flow inertia}

A restoring force alone does not determine a frequency: the same energy cost can produce different frequencies if the required mass flows have different inertias. For breathing, the density rises and falls throughout the core; for a quadrupole, matter moves preferentially along one axis and away from the others. These motions need not encounter the same restoring forces even when they involve the same equilibrium core.

We calculate the normal modes by linearizing the Gross--Pitaevskii--Poisson equations about the stationary solution. In each angular sector the Bogoliubov--de Gennes (BdG) equations couple the density and phase fluctuations to the perturbed gravitational potential of the core. The BH potential remains fixed, but the gravitational field of the core responds to its moving matter. The full radial equations, boundary conditions and mode normalization are given in the analytical derivations in the Supplemental Material~\cite{Supplemental}.

At fixed background, contact repulsion raises the energy cost of a density fluctuation, whereas the gravitational field generated by that fluctuation contributes a negative quadratic energy. A spatial variation of the condensate phase produces a mass current; its quadratic energy is the kinetic energy of that flow. The fixed BH affects both the background and the restoring forces, but does not itself respond to the fluctuation. These distinct contributions explain why compression and shape deformation need not have the same frequency.

For a stable equilibrium, the lowest squared frequency in each angular sector is the minimum of the restoring stiffness divided by the flow inertia. In the radial BdG description, with $u_\ell$ and $v_\ell$ the two opposite-frequency field amplitudes, $f=u_\ell+v_\ell$ is the density-channel amplitude, with density perturbation proportional to $\phi_0 f/r$. The operators $L_+$ and $L_-$ describe the density stiffness and inverse flow inertia, respectively; their explicit radial forms are given in the analytical derivations in the Supplemental Material~\cite{Supplemental}. With the radial inner product $\langle a,b\rangle_r=\int_0^\infty ab\,dr$, the variational principle reads
\begin{equation}
\hat\omega_{\min}^2\leq
\frac{\langle f,L_+f\rangle_r}{\langle f,L_-^{-1}f\rangle_r}
\equiv\mathcal Q[f].\label{eq:rayleighmain}
\end{equation}
Here $f$ is any admissible nonzero trial amplitude; for breathing it must conserve the total core mass, and the inverse excludes the constant-phase zero mode. The denominator measures the kinetic energy of the flow required to produce the density change, in the same normalization as the numerator. Allowing different radial shells to move by different amounts can lower the frequency relative to a prescribed motion. This is the basis of both the dipole bound and the shift of the breathing--quadrupole crossing. The Supplemental Material~\cite{Supplemental} derives the quotient and connects it to the ordinary inertia of each trial motion.

\subsection{Trial motions and restoring energies}

Consider the three mass-preserving trial motions in Fig.~\ref{fig:schematic}. They are generated by a translation or by a deformation linear in position. They expose the restoring energies of each angular sector; the exact modes can also redistribute mass between radial shells.

The equilibrium kinetic, self-gravitational, BH interaction and repulsive contact energies are denoted by $T$, $W$, $\Wb$ and $U$, respectively, in units $M_c L_0^2/T_0^2$. In terms of $q$,
\begin{align}
T&=2\pi\int_0^\infty(q')^2dr,& W&=2\pi\int_0^\infty\Phi_0q^2dr,\\
\Wb&=-4\pi\beta\int_0^\infty \frac{q^2}{r}dr,&
U&=2\pi\kappa\int_0^\infty\frac{q^4}{r^2}dr .
\end{align}
Both gravitational energies are negative. The kinetic and contact energies are positive.

\subsection{Breathing: the cost of raising the density}

The breathing motion is described by a positive dimensionless dilation parameter $a$. We consider the mass-preserving trial transformation $\phi_a(r)=a^{3/2}\phi_0(ar)$. It describes a uniform radial contraction or expansion without changing the shape of the density profile: a linear size is divided by $a$, and the density is multiplied by $a^3$. The kinetic energy scales as $a^2$, the Newtonian gravitational energies as $a$, and the contact energy as $a^3$. Therefore
\begin{equation}
E(a)=a^2 T+a(W+\Wb)+a^3U.\label{eq:Ea}
\end{equation}
The core is in equilibrium at $a=1$, so
\begin{equation}
2T+W+\Wb+3U=0.\label{eq:virial}
\end{equation}
This is the virial relation. Writing $a=1+\epsilon$ for a small displacement $\epsilon$, the quadratic energy cost is $E''(1)\epsilon^2/2$, with $E''(1)=2T+6U$. To linear order the fluid velocity is $\mathbf v=-\dot\epsilon\mathbf r$, where the dot denotes a derivative with respect to dimensionless time. The dimensionless moment $I=\int r^2\rho_0d^3r$ gives the flow inertia for this motion, with kinetic energy $I\dot\epsilon^2/2$. The harmonic equation $I\ddot\epsilon+E''(1)\epsilon=0$ gives the variational frequency
\begin{equation}
\hat\omega_{M,\mathrm{var}}^2=\frac{2T+6U}{I}.\label{eq:wM}
\end{equation}
Equation~\eqref{eq:wM} is equivalent, after using the virial relation, to the radial pulsation expression in Eq.~(B51) of Ref.~\cite{Chavanis2019}. Here the homologous trial motion is evaluated on the self-consistent equilibrium rather than a prescribed Gaussian profile. For this homologous compression, contact repulsion contributes three times as much restoring stiffness per unit energy as wave dispersion. Both gravitational energies are linear in $a$, so their second derivatives vanish. Gravity nevertheless fixes the stationary energy balance and determines the equilibrium profile and hence the values of $T$, $U$ and $I$.

\subsection{Quadrupole: the cost of changing shape}

The quadrupolar deformation is parametrized by the dimensionless strain $s$. We consider the trial deformation $\phi_s(\mathbf r)=\phi_0(|\Lambda^{-1}(s)\mathbf r|)$, where $\Lambda(s)=\mathrm{diag}(e^s,e^{-s/2},e^{-s/2})$. It stretches one axis by $e^s$ and shrinks the other two by $e^{-s/2}$. This trial deformation preserves the volume and density of each moving fluid element, since $\det\Lambda=1$. Consequently, the contact interaction energy remains unchanged:
\begin{equation}
\frac{\kappa}{2}\int\rho_0^2(\Lambda^{-1}\mathbf r)d^3r=U.
\end{equation}
The deformation does, however, change the kinetic and gravitational energies. Spherical symmetry gives $T(s)=T(e^{-2s}+2e^s)/3$. For either gravitational term, the separation vector (between a mass element and the BH, or between two core mass elements) is stretched by the same trial transformation. Because the equilibrium is spherical, all orientations of the original separation have equal angular weight. Let $\hat{\mathbf n}$ be the unit vector along that separation, and let $\Omega$ denote its solid-angle direction, with $d\Omega=\sin\theta\,d\theta\,d\varphi$. The angularly averaged inverse separation is multiplied by
\[
\begin{aligned}
\langle|\Lambda(s)\hat{\mathbf n}|^{-1}\rangle_\Omega
&\equiv \frac{1}{4\pi}\int\frac{d\Omega}{|\Lambda(s)\hat{\mathbf n}|}\\
&=1-\frac{s^2}{5}+\mathcal{O}(s^3),
\end{aligned}
\]
where the integral runs over the full solid angle $4\pi$. The curvatures are therefore $2T$ and $-2(W+\Wb)/5$, respectively. The flow inertia is $I/2$, since $\mathbf v\propto(r_1,-r_2/2,-r_3/2)$, where $r_i$ are Cartesian coordinates with the stretched axis chosen as the first (polar) axis. Thus
\begin{equation}
\hat\omega_{Q,\mathrm{var}}^2=
\frac{2T-\frac25(W+\Wb)}{I/2}
=\frac{28T+12U}{5I}.\label{eq:wQ}
\end{equation}
The last expression uses Eq.~\eqref{eq:virial}. The $U$ term here is indirect: it enters through the equilibrium energy balance, not a change of contact energy under the chosen shear. A true quadrupole may also compress some parts of the core while expanding others, so it is not generally free of a direct contact-energy cost.

Writing $x=U/T$, the ratio of the two trial frequencies is now independent of their common scale $T/I$:
\begin{equation}
\frac{\hat\omega_{Q,\mathrm{var}}^2}{\hat\omega_{M,\mathrm{var}}^2}
=\frac{28+12x}{5(2+6x)},\qquad x=U/T.\label{eq:twofac}
\end{equation}
At $x=1$ the trial frequencies coincide; breathing lies lower for $x<1$, but higher for $x>1$. In the limits $x\to0$ and $x\to\infty$, the inverse frequency ratio $\hat\omega_{M,\mathrm{var}}/\hat\omega_{Q,\mathrm{var}}$ tends to $\sqrt{5/14}$ and $\sqrt{5/2}$, respectively, reproducing the isolated sum-rule limits \cite{Giovanazzi2001,Ghosh2002}. The isolated-core trial criterion $U=T$ follows from the same sum-rule expressions. A BH does not alter the scaling powers in Eq.~\eqref{eq:Ea}. Rather, it changes the density, and hence the relative importance of the contact energy. This is how a central attraction can make breathing the faster motion even though the individual frequencies of both modes rise. The different contributions to the restoring forces for these trial motions are summarized in Table~\ref{tab:four}.

\begin{table*}[tbp]
\caption{Restoring energies of the trial motions. The two internal modes share the squared-frequency scale $T/I$.}
\label{tab:four}

\centering\small
\begin{tabular}{llll}
\toprule
sector & motion & restoring energy & controlled by\\
\midrule
$\ell=0$ & isotropic dilation & $T$, $U$ directly & $U/T$\\
$\ell=1$ & rigid displacement & $\Wb$ only & $\rc$, $\beta\!\to\!0$\\
$\ell=2$ & fixed-volume deformation\ & $T$, $W{+}\Wb$; $U$ unchanged & $U/T$ (virial)\\
outer & single particle & asymptotic field & Coulomb $1{+}\beta$\\
\bottomrule
\end{tabular}

\end{table*}

Strong repulsion supports a bulk radius $R_{\rm TF}\propto\sqrt{\kappa/\beta}$ in the Thomas--Fermi (TF) approximation at large $\beta$, distinct from the noninteracting Coulomb size $\propto\beta^{-1}$ (Appendix~\ref{app:bench}). Quantum pressure remains essential at the BH cusp and at the dilute edge. The weakly bound exterior excitation spectrum is approximately Coulombic. $n$ denotes the principal index, $n_r$ the radial excitation number and $\delta_{n\ell}$ the quantum defect:
\begin{equation}
\hat\omega_{n\ell}\simeq-\hat\mu-\frac{(1+\beta)^2}{2(n-\delta_{n\ell})^2},\qquad n=n_r+\ell+1,\label{eq:coulomb}
\end{equation}
The hydrogenic limit without a quantum defect also appears in Ref.~\cite{Chaika2026}. These dilute exterior levels are distinct from the collective motions under study.

\section{Black-hole-induced dipole pinning}\label{sec:soft}

An isolated core can translate without changing its energy. With a fixed BH, let $\mathbf X$ denote the displacement in scaled coordinates and $X=|\mathbf X|$. A rigid trial translation $\phi_{\mathbf X}(\mathbf r)=\phi_0(|\mathbf r-\mathbf X|)$ changes only the mutual gravitational energy,
\begin{equation}
\Wb(\mathbf X)=-\beta\int\frac{\rho_0(r)}{|\mathbf r+\mathbf X|}d^3r
=\beta\Phi_0(X).
\end{equation}
At the centre, using Cartesian derivatives $\partial_i$ and the Kronecker delta $\delta_{ij}$, Poisson's equation gives $\partial_i\partial_j\Phi_0(0)=(4\pi\rho_{\rm c}/3)\delta_{ij}$ for the isolated core. The stiffness is $4\pi\beta\rho_{\rm c}/3$ and the translated mass is unity. Since translation is an exact zero mode at $\beta=0$,
\begin{equation}
\boxed{\lim_{\beta\to0^+}\frac{\wdip^2}{\beta}=\frac{4\pi}{3}\rho_{\rm c}(\kappa).}\label{eq:pin}
\end{equation}
Equation~\eqref{eq:pin} agrees with the point-mass limit of Eq.~(8) of Ref.~\cite{Chaika2026}. With the central circular-orbit frequency in the isolated core defined by $\hat\Omega_c^2=4\pi\rho_{\rm c}/3$, the leading dipole frequency is $\sqrt\beta\,\hat\Omega_c$. This is a collective displacement of the core, distinct from the radial epicyclic frequency $2\hat\Omega_c$ of a test particle oscillating about a small circular orbit in the isolated core. Repulsion lowers $\rho_{\rm c}$ and softens weak pinning. The extrapolated dipole slopes agree with the predictions from independent continuum collocation at all three couplings in Table~\ref{tab:pin} (Supplemental Sec.~\ref{ext-app:pinledger}).

\begin{table}[htbp]
\caption{Weak-pinning slopes of $\hat\omega_{\rm d}^2$ with respect to $\beta$. The central densities come from continuum collocation; $S^{(0)}$ is obtained by extrapolating the dipole eigenvalues first in $\beta$ and then in $h$. The relative agreement is better than $10^{-6}$, while the change between successive grid extrapolations is at most $1.3\times10^{-6}$. These are convergence diagnostics, not continuum error bounds.}
\label{tab:pin}
\centering\small
\begin{tabular}{cccc}
\toprule
$\kappa$&$\rc$&$4\pi\rc/3$&$S^{(0)}$\\
\midrule
0  & 0.004399825 & 0.018429946 & 0.018429944\\
1  & 0.004144578 & 0.017360766 & 0.017360765\\
10 & 0.002701678 & 0.011316764 & 0.011316763\\
\bottomrule
\end{tabular}

\end{table}

\subsection{Allowing the density to readjust}\label{sec:bound}

At finite BH mass the core can lower its oscillation frequency by deforming internally. A rigid trial displacement $\bm X=X\hat{\mathbf z}$ produces the turning-point perturbation $\delta\psi=-X\cos\theta\,\phi_0'(r)$. Take its reduced radial density amplitude to be $f=r\phi_0'$, up to normalization. This dipole is orthogonal to the monopole phase mode. Using the radial operators defined in Supplemental Eq.~\eqref{ext-eq:Lpm}, and writing $L_\pm^{(\ell)}$ for their angular sectors, we note that $L_-^{(\ell)}=L_-^{(0)}+\ell(\ell+1)/2r^2$ and the nodeless $q$ is the ground state of $L_-^{(0)}$, the phase operator is strictly positive for $\ell>0$.

Applying the $\ell=1$ operator to $rq$
and using $L_-^{(0)}q=0$ gives
\begin{equation}
L_-^{(1)}(rq)=-f ,
\label{eq:commutator}
\end{equation}
the radial form of $\mathcal L_-(z\phi_0)=-\partial_z\phi_0$, where $\mathcal L_-$ is the full three-dimensional phase operator whose reduced radial form is $L_-^{(\ell)}$. Differentiating the
stationary equation, the translation-invariant internal forces cancel and only
the gradient of the fixed BH remains,
\begin{equation}
L_+^{(1)}f=-\beta\,\phi_0/r .
\label{eq:lplusf}
\end{equation}
With $4\pi\int r^2\phi_0^2dr=1$, these give
$\langle f,L_-^{-1}f\rangle=-\int r^3\phi_0\phi_0'\,dr=3/(8\pi)$ and
$\langle f,L_+f\rangle=-\beta\int\phi_0\phi_0'\,dr=\beta\phi_0(0)^2/2$; the
boundary terms vanish and the finite cusp lies in the quadratic-form domain. Equation~\eqref{eq:lplusf} is understood weakly there.
Hence
\begin{equation}
\mathcal{Q}[f]=\frac{\beta\phi_0(0)^2/2}{3/(8\pi)}=\frac{4\pi}{3}\beta\rho_{\rm b}(0),
\end{equation}
the squared rigid-translation frequency $\hat\omega_{{\rm d},\rm rigid}^2$. The variational principle, Eq.~\eqref{eq:rayleighmain}, gives
\begin{equation}
\boxed{\wdip^2< \frac{4\pi}{3}\beta\rho_{\rm b}(0),\quad \beta>0.}\label{eq:dbound}
\end{equation}
Equality would require $L_+f=\wdip^2 L_-^{-1}f$ in the weak sense. Equations~\eqref{eq:commutator} and \eqref{eq:lplusf} would then imply $\wdip^2=\beta/r^3$ wherever $\phi_0$ is nonzero, which is impossible for a constant eigenfrequency at positive $\beta$. At $\beta=0$ the translation is an exact zero mode. The central density sets the stiffness of rigid translation, not the stiffness of the true dipole. On the stable spherical branch, internal motion can only lower the frequency relative to this estimate on the compressed equilibrium (Table~\ref{tab:dipbound}).

The BH changes the equilibrium density, while internal deformation reduces the stiffness per unit inertia of the moving core. Define the saturation factor $S_d=\wdip^2/[(4\pi/3)\beta\rho_{\rm b}(0)]$. For stable pinned configurations, $0<S_d<1$. The two effects separate exactly:
\begin{equation}
\boxed{\frac{\wdip^2}{(4\pi/3)\beta\rho_{\rm c}}=\frac{\rho_{\rm b}(0)}{\rho_{\rm c}}S_d.}\label{eq:dipsecond}
\end{equation}
The first factor measures equilibrium compression; the second measures dynamical relaxation on that equilibrium. Both tend to unity in the weak-pinning limit along a continuous equilibrium branch. At each of the three sampled positive mass ratios in Table~\ref{tab:dipbound}, $S_d$ decreases across the four sampled couplings; this is not a general monotonicity theorem. For $\kappa=0$ and $\beta\gg1$, $\rho_{\rm b}(0)\to\beta^3/\pi$ and $\wdip\to3\beta^2/8$ (the $1s\to2p$ excitation). The squared frequency approaches only $27/256$ of the bound: dominance of the BH does not make the core rigid.

At $(\kappa,\beta)=(300,0.2)$, $\rho_{\rm b}(0)=7.20\times10^{-4}$ gives $\hat\omega_{{\rm d},\rm rigid}=0.02456$, but $\hat\omega_{\rm d}=0.01395$: radial freedom lowers the frequency by about $43\%$ (squared-frequency ratio $0.323$). For $\kappa=0$ at $\beta=0.05$, compression raises the frequency $18.8\%$ above the weak-pinning law even though relaxation lowers it relative to the finite-mass bound. The dipole is slower than both internal modes at the representative points.

\begin{table}[tbp]
\caption{Squared dipole frequency relative to the rigid-translation upper bound, $\wdip^2/[(4\pi/3)\beta\rho_{\rm b}(0)]$. A ratio below unity quantifies the softening due to internal deformation. The values are rounded from the independent $h=0.05$ calculation; the approximate entries at $\beta=1$ indicate the trend rather than precision values; see the Supplemental Material~\cite{Supplemental}.}
\label{tab:dipbound}
\centering\small
\begin{tabular}{cccc}
\toprule
$\kappa$ & $\beta=0.05$ & $\beta=0.2$ & $\beta=1$\\
\midrule
0   &0.819&0.539&$\approx0.23$\\
20  &0.793&0.479&$\approx0.16$\\
100 &0.747&0.396&$\approx0.10$\\
300 &0.698&0.323&$\approx0.067$\\
\bottomrule
\end{tabular}

\end{table}

\subsection{If the black hole is allowed to move}

Joint translation of a free BH--core system remains a zero mode. Relative rigid motion instead has reduced inertia $\beta/(1+\beta)$, giving the relative rigid-motion frequency $\hat\omega_{\rm rel,rigid}^2=4\pi(1+\beta)\rho_{\rm b}(0)/3$. The ratio to the fixed-BH rigid squared frequency is $(1+\beta)/\beta$, the same reduced-mass factor independently obtained in Ref.~\cite{Chaika2026}, Eqs.~(8)--(9). The relative estimate remains finite at weak pinning because mainly the BH moves. Core deformation requires a coupled recoil calculation beyond the rigid estimate; see Refs.~\cite{Zhang2026,Chaika2026}.

There is, however, a simplification for breathing and shape modes. A displacement $\mathbf X$ of the BH produces a change $\delta V_\bullet$ in its dimensionless potential:
\[
\delta V_\bullet=-\beta\frac{\mathbf X\cdot\mathbf r}{r^3}+\mathcal{O}(X^2).
\]
The potential is purely dipolar. Conversely, with radial unit vector $\hat{\mathbf r}$, the force from a density perturbation is proportional to $\int Y_{\ell m}\hat{\mathbf r}\,d\Omega$, which vanishes except for $\ell=1$. This selection rule, also obtained in Ref.~\cite{Chaika2026}, protects the breathing--quadrupole crossing on the same spherical Newtonian equilibrium, but not against nonspherical backgrounds, nonlinear couplings or horizon physics.

\section{Where the breathing and quadrupole frequencies cross}\label{sec:order}

The trial motions identify the competition that permits a crossing. Its location, however, depends on how much each mode can lower its frequency by redistributing the motion among radial shells. We compare the fundamentals of the two angular sectors, rather than the fixed-principal-index ordering studied in Ref.~\cite{Chaika2026} (Appendix~\ref{app:bench}).

The factor $Z_a=\hat\omega_a/\hat\omega_{a,\mathrm{var}}\leq1$, for $a=M,Q$, measures the softening due to radial freedom. Combining them with Eq.~\eqref{eq:twofac},
\begin{equation}
R_{\rm QM}\equiv\frac{\wQ}{\wM}
=\sqrt{\frac{28+12x}{5(2+6x)}}\frac{Z_Q}{Z_M}.\label{eq:nonaffinity}
\end{equation}
The first factor is fixed by the equilibrium energies; the second measures the unequal radial relaxation of the two modes. On the isolated sequence ($\beta=0$), $Z_Q/Z_M$ rises from $0.926$ at $\kappa=0$ to $1.050$ at $\kappa=300$. The $\kappa=0$ endpoint uses the published trial sum-rule frequencies of Ref.~\cite{Giovanazzi2001}, also recovered by the independent calculation. Over this range $Z_Q$ rises from $0.889$ to $0.985$, whereas $Z_M$ changes much less: repulsion makes the volume-preserving deformation a better description of the quadrupole. Near $\kappa\simeq35$ (independently recovered at $U/T\simeq0.293$), $Z_Q/Z_M=1$ and the variational and BdG frequency ratios coincide. This is not a mode crossing, which would also require $U/T=1$. Supporting isolated-background values are given in the Numerical Verification Note.

For $\kappa=300$, adding a BH with $\beta=0.2$ increases the dimensionless breathing frequency $\wM$ from $0.0181965$ to $0.0309767$, and the quadrupole frequency $\wQ$ from $0.0184019$ to $0.0303480$. Both rise, but breathing becomes faster than the quadrupole: $R_{\rm QM}$ changes from $1.011283$ to $0.979706$ (ratios evaluated before rounding the frequencies). The equilibrium energy ratio $U/T$ increases from $1.1835$ to $1.6105$. Table~\ref{tab:var} shows why the trial-motion crossing occurs too early. At $\beta=0.2$ the assigned dilation overestimates breathing by $17.24\%$, whereas the shear overestimates the quadrupole by $7.81\%$. The core can reduce the restoring stiffness per unit inertia of breathing by changing the motion of different radial shells. Additional radial functions in the same $\ell=0$ and $\ell=2$ sectors can describe this relaxation; higher powers of the trial deformation amplitude alone cannot, since a linear frequency is set by the quadratic part of the energy.

The crossing is located at BH mass ratio $\beta_c$ for fixed $\kappa$, or contact coupling $\kappa_c$ for fixed $\beta$. The two sectors have different angular momentum and cannot mix at linear order. A true crossing, not an avoided crossing, is therefore possible. At $\kappa=300$, the refined BdG crossing lies within the conservative numerical bracket
\begin{equation}
\boxed{\beta_c=0.0570\pm0.0002,\qquad U/T\simeq1.320.}\label{eq:targetcrossings}
\end{equation}
At $\kappa=300$, an independent full BdG calculation gives crossing roots $0.0571274$, $0.0570608$, and $0.0570441$ at $h=0.1$, $0.05$, and $0.025$ for $R_{\rm box}=60$. Richardson extrapolation gives $0.0570385$; the larger box shifts the root by about $2.5\times10^{-5}$. The bracket incorporates grid, domain and implementation dependence rather than representing a statistical confidence interval \cite{Supplemental}. The shift from $U/T=1$ is not a change in the trial energy balance: the equilibrium energies already include the BH-induced compression. Rather, breathing benefits more than the quadrupole from internal radial readjustment. A larger contact energy is therefore needed to raise breathing to the quadrupole frequency. The trial-motion frequency ratio in Eq.~\eqref{eq:nonaffinity} is then $0.940$; the ratio of relaxation factors $Z_Q/Z_M\simeq1.064$ compensates for it. Allowing an additional radial displacement brings the trial ratio close to the BdG result at this crossing, illustrating the importance of radial readjustment (see the Supplemental Material~\cite{Supplemental}).

The dipole softening and the displacement of the crossing have a common origin: a prescribed motion has a higher squared frequency than the fundamental when the mode can lower its stiffness per unit inertia through internal redistribution. The dipole probes one such variational excess, while the crossing probes the difference of two (Supplemental Eqs.~\eqref{ext-eq:ritzgap} and \eqref{ext-eq:dipresolvent}).

\begin{table}[tbp]
\caption{Trial-motion estimates and BdG frequencies at $\kappa=300$.
The excess $100(\hat\omega_{\rm var}/\hat\omega_{\rm BdG}-1)$ in percent measures radial mode relaxation of the
two angular sectors. The crossing-convergence analysis is in Sec.~\ref{ext-app:pinledger} of
the Supplemental Material~\cite{Supplemental}.}\label{tab:var}
\centering\small
\begin{tabular}{ccccc}
\toprule
$\beta$ & mode & $\hat\omega_{\rm var}$ & $\hat\omega_{\rm BdG}$ & excess \\
\midrule
0 & $M$ & 0.019395 & 0.018197 & 6.58\% \\
0 & $Q$ & 0.018678 & 0.018402 & 1.50\% \\
0.2 & $M$ & 0.036318 & 0.030977 & 17.24\% \\
0.2 & $Q$ & 0.032717 & 0.030348 & 7.81\% \\
\bottomrule
\end{tabular}

\end{table}

\begin{figure}[tbp]
\centering
\includegraphics[width=0.92\linewidth]{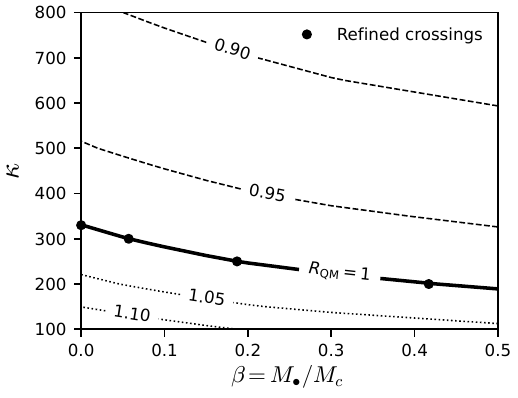}
\caption{Ratio of the quadrupole and breathing frequencies, $R_{\mathrm{QM}}=\wQ/\wM$, as a function of self-interaction strength $\kappa$ and BH-to-core mass ratio $\beta$. The thick contour marks equality of the two frequencies. Filled circles indicate refined crossing estimates. Above the interpolated boundary the quadrupole is slower than breathing; below it the ordering is reversed. Structure between the calculated equilibria is unresolved.}
\label{fig:plane}
\end{figure}

Figure~\ref{fig:plane} displays the resulting ordering boundary. The isolated crossing is near $\kappa_c=330$. At $\kappa=250$ and $200$, the BH mass ratios needed to reverse the ordering are approximately $0.187$ and $0.417$. Across these four points (isolated through $\kappa=200$), $U/T$ at the true crossing rises from $1.25$ to $1.573$ (intermediate values $1.320$ and $1.433$). The required ratio $Z_Q/Z_M$ increases from about $1.051$ to $1.105$ along this part of the boundary: unequal relaxation becomes progressively more important. The local slope of the crossing follows by differentiating $F=\ln R_{\rm QM}=0$:
\begin{equation}
\frac{d\kappa_c}{d\beta}=-\frac{\partial_\beta F}{\partial_\kappa F}
\simeq-482\quad\text{near }(300,0.0570).\label{eq:boundaryslope}
\end{equation}
The negative slope means that a heavier BH requires less particle repulsion to reverse the ordering. Both derivatives include the response of the equilibrium profile; the numerical slope is an indicative production estimate (see Supplemental Material). At stronger pinning the continuation gives $\kappa_c\simeq141$ at $\beta=1$, $74.124$ at $\beta=3$ (where $U/T\simeq2.057$ and the required $Z_Q/Z_M\simeq1.167$), and $34.153\pm0.002$ at $\beta=8$. In the strong-pinning limit the critical coupling scales as $\beta^{-1}$ if the crossing persists (Appendix~\ref{app:bench}).

\begin{figure*}[t]
\centering
\includegraphics[width=0.92\textwidth]{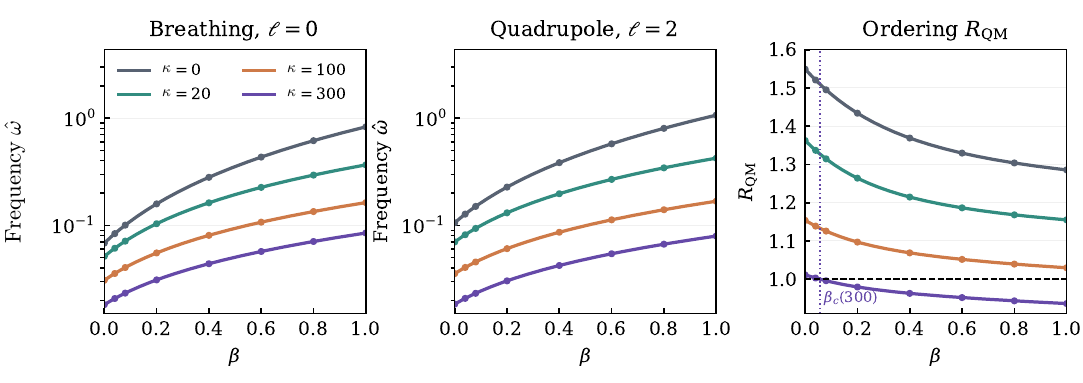}
\caption{Breathing and quadrupole frequencies and their ratio for the four physical scenarios: self-gravity alone, with contact repulsion, with a BH, and with both. The dashed horizontal line marks $R_{\rm QM}=1$ and the dotted vertical line the refined crossing at $\kappa=300$, $\beta_c\simeq0.0570$. Curves interpolate the calculated frequencies; numerical details are given in the Supplemental Material~\cite{Supplemental}.}
\label{fig:fourscenarios}
\end{figure*}

Figure~\ref{fig:fourscenarios} separates the effects of central attraction and repulsion by comparing four cases at fixed $M_c$ and $m_\phi$: self-gravity alone, the addition of repulsion, the addition of BH attraction, and their combination. The shifts are not additive: the BH changes the contact pressure by compressing the core, while repulsion reshapes the density on which the BH acts. The BH-induced reversal is the part of the diagram where $R_{\rm QM}(\kappa,0)>1$ and $R_{\rm QM}(\kappa,\beta)<1$, not the reversal that is already known at large $\kappa$ in isolation.

At the two reference equilibria ($\kappa=300$, $\beta=0$ and $0.2$), both internal modes lie well below the continuum threshold $-\hat\mu$. The opposite orderings are also recovered by solving the unsquared BdG equations for the two amplitudes directly on the larger domain (Supplemental Material~\cite{Supplemental}). At five couplings, our monopole and pinned-dipole frequencies agree with figure-extracted values of Ref.~\cite{Chaika2026} to nominal relative differences below $10^{-4}$ (Supplemental Table~\ref{ext-tab:chaika}), subject to extraction and grid errors.

\section{How a gravitational tide probes the oscillations}\label{sec:tide}

A crossing in the free spectrum need not produce a resonance in every gravitational observable. Excitation requires a spatial overlap between the applied field and the mode. For a point-mass perturber distant from the core, the constant term of its potential has no effect and the uniform force can be transformed away in a freely falling frame (or drives the pinned dipole if the BH is held fixed). The first genuine tide is quadrupolar. Higher multipoles enter at higher order in the ratio of core size to perturber distance. In a source-free region the regular spherically symmetric component of a Newtonian potential is constant, so it cannot excite a mass-conserving breathing motion. Thus the quadrupole is the lowest internal mode driven directly by a distant tide. 

For an axisymmetric forcing, let the quadrupolar Legendre polynomial be $P_2(\cos\theta)=(3\cos^2\theta-1)/2$ and define the dimensionless tidal curvature $\hat{\mathcal E}$ through the applied potential $\Phi_{\rm tid}$, and the induced quadrupole moment $D_2$, by
\begin{align}
\Phi_{\rm tid}&=-\frac12\hat{\mathcal E}r^2P_2(\cos\theta),\\
D_2&=\int\delta\rho\,r^2P_2(\cos\theta)d^3r.\label{eq:tidedef}
\end{align}
The physical induced moment is $D_{2,\rm phys}=M_cL_0^2D_2$, and the curvature unit is $T_0^{-2}$. The susceptibility is $\hat\chi_2=D_2/\hat{\mathcal E}$, with physical value $\chi_{2,\rm phys}=M_cL_0^2T_0^2\hat\chi_2$. All five $m$ components have the same radial response for a spherical core. This is a diffuse-core Newtonian susceptibility, rather than the surface Love number of a compact object \cite{Sennett2017,Arana2025}. For dimensionless driving frequency $\hat\Omega$, $\hat\chi_2(0)$ denotes the static susceptibility ($\hat\Omega=0$). 

First consider a static tide stretching the core along its polar axis. The prescribed shear of Sec.~\ref{sec:four} induces $D_2=Is+\mathcal{O}(s^2)$ and costs $K_Qs^2/2$, with $K_Q=2T-2(W+\Wb)/5$. The tidal interaction lowers the energy by $\hat{\mathcal E}Is/2$. Minimizing gives the trial-deformation susceptibility $\hat\chi_{2,\rm var}$:
\begin{equation}
\hat\chi_{2,\rm var}=\frac{I^2}{2K_Q}=\frac{I}{\hat\omega_{Q,\rm var}^2}.\label{eq:chiaff}
\end{equation}
A compact and stiff core deforms less; the response depends on both its inertia and stiffness. An oscillating tide can excite several quadrupole modes, each with a different radial pattern of mass motion. A mode contributes strongly if its density perturbation has a large quadrupole moment. Its response also grows as the driving frequency approaches its natural frequency. The total strength of these couplings is fixed by the equilibrium moment of inertia $I$. Their strength-weighted mean squared frequency is the frequency squared of the prescribed shear, $\hat\omega_{Q,\rm var}^2$. These identities follow from the continuity equation and the energy cost of the shear; their derivation, including the continuum contribution, is given in the analytical derivations in the Supplemental Material~\cite{Supplemental}.

For discrete quadrupole modes of frequency $\hat\omega_n$, let $w_n\geq0$ denote the fraction of the total tidal strength carried by mode $n$. The frequency-dependent susceptibility can then be written as
\begin{equation}
\frac{\hat\chi_2(\hat\Omega)}{I}=
\sum_n\frac{w_n}{\hat\omega_n^2-\hat\Omega^2}
+\text{continuum contribution}.\label{eq:tidalmodes}
\end{equation}
The discrete weights and the continuum weight together sum to unity. The exact integral representation and its first-moment identity are given in Supplemental Eq.~\eqref{ext-eq:tidalspectral}. The response has poles at discrete quadrupole frequencies with nonzero tidal overlap. The undamped response in Eq.~\eqref{eq:tidalmodes} is evaluated away from the spectrum. Equality of the monopole and quadrupole frequencies creates no additional pole, since their angular sectors are independent. At exact resonance a finite steady-state amplitude in this linear model requires damping. This separation applies to oscillations about the spherical equilibrium. A weak static axisymmetric tide also deforms the equilibrium itself; oscillations about that deformed core can mix breathing with the axisymmetric quadrupole at first order in the tidal curvature. The crossing is then no longer protected by spherical symmetry. An avoided crossing requires a nonzero mixing matrix element, including the change in the equilibrium density and its gravitational field.

In a static tide, a slow mode contributes more deformation per unit coupling strength than a fast mode. Allowing the core to adjust its radial motion can only increase its compliance relative to the prescribed shear. Conversely, even if all the tidal strength were concentrated in the lowest quadrupole, the response could not exceed the corresponding single-mode value. These observations give the bounds
\begin{equation}
\boxed{\frac{I}{\hat\omega_{Q,\rm var}^2}\leq\hat\chi_2(0)
\leq\frac{I}{\hat\omega_Q^2}.}\label{eq:chibounds}
\end{equation}

For comparison between cores, a useful radius-normalized response is $\bar\chi_2=G\chi_{2,\rm phys}/r_{1/2,\rm phys}^5=\hat\chi_2/r_{1/2}^5$; the half-mass radius is a convention, not a material surface. Define the normalized response $\mathcal S_Q=\hat\chi_2(0)\hat\omega_Q^2/I$. Equation~\eqref{eq:chibounds} gives $Z_Q^2\leq\mathcal S_Q\leq1$. Table~\ref{tab:tide} illustrates both bounds: the susceptibility falls by a factor of about 24 between $\beta=0.050$ and $0.711$ but remains smooth through the mode crossing. The near-unity values of $\mathcal S_Q$ show that the static response is close to the upper bound set by the lowest quadrupole. The decrease in $Z_Q^2$ shows why a prescribed shear becomes a poorer description as the BH compresses the core. The separation of the two bounds leaves room for radial readjustment; it is not a direct measurement of the fraction of oscillator strength in one mode.

\begin{table}[htbp]
\caption{Static quadrupole susceptibility $\hat\chi_2=D_2/\hat{\mathcal E}$ and its spectral bounds at $\kappa=300$. As the BH mass increases, the core becomes less deformable. The normalized response $\mathcal S_Q$ lies between $Z_Q^2$ and unity. Numerical checks are given in the Supplemental Material~\cite{Supplemental}.}\label{tab:tide}
\centering\small
\begin{tabular}{ccccc}
\toprule
$\beta$ & $\hat\chi_2(0)/10^5$ & $\hat\omega_Q$ & $Z_Q^2$ & $\mathcal S_Q$\\
\midrule
0.050 & 3.0538 & 0.021429 & 0.9463 & 0.9849\\
0.057 & 2.8792 & 0.021850 & 0.9424 & 0.9840\\
0.080 & 2.3916 & 0.023227 & 0.9293 & 0.9811\\
0.322 & 0.5519 & 0.037573 & 0.8006 & 0.9567\\
0.711 & 0.1264 & 0.061152 & 0.6789 & 0.9360\\
\bottomrule
\end{tabular}

\end{table}

\subsection{The potential experienced by an interior tracer}\label{sec:tidecheck}

\begin{figure}[tbp]
\centering
\includegraphics[width=0.82\linewidth]{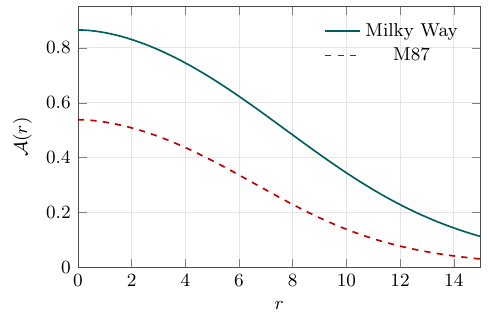}
\caption{Radial interior transfer $\mathcal A(r)$, defined in Eq.~\eqref{eq:radialamplification}, for the Milky Way and M87 reference scalings.
The $r=0$ values are evaluated from Supplemental Eq.~\eqref{ext-eq:centralamplification}.
The induced potential has the same tidal sign as the applied field.
Both curves describe response per unit idealized global static tide.}
\label{fig:tidal}
\end{figure}

A star inside a core does not respond simply to its integrated quadrupole moment. Write the induced dimensionless potential as $\delta\Phi_{\rm ind}=p_2(r)P_2(\cos\theta)/r$, with $p_2$ now the radial coefficient for the Legendre-polynomial normalization; the static induced-to-applied potential ratio $\mathcal A(r)$ is
\begin{equation}
\mathcal A(r)=-\frac{2p_2(r)}{\hat{\mathcal E}r^3}.
\label{eq:radialamplification}
\end{equation}
The finite central limit $\mathcal A_0=\lim_{r\to0}\mathcal A(r)$ describes an additional tidal curvature. The question for an embedded star is whether the induced field is comparable to the applied tide, and over what part of the core. Figure~\ref{fig:tidal} shows this response for two reference equilibria.

Poisson's equation gives the radial potential (the analytical derivations in the Supplemental Material~\cite{Supplemental}). For the Milky Way and M87 reference scalings defined below, the central ratios are $0.865$ and $0.538$, so the total curvature is enhanced by factors $1.865$ and $1.538$. Their dimensionless half-mass radii $r_{1/2}=7.9084$ and $6.1785$ give radius-normalized static susceptibilities $1.784$ and $1.404$. The response declines outward, as Fig.~\ref{fig:tidal} shows; at $r=1$ the ratios are $0.855$ and $0.530$, and at $r=5$ they are $0.688$ and $0.389$. The integrated quadrupole fixes the far-field potential, not this interior profile. An interior tracer therefore probes the radial redistribution of mass, not merely its integrated moment.

\section{Core size and collective spectrum}\label{sec:structure}

\begin{figure*}[t]
\centering
\includegraphics[width=0.88\textwidth]{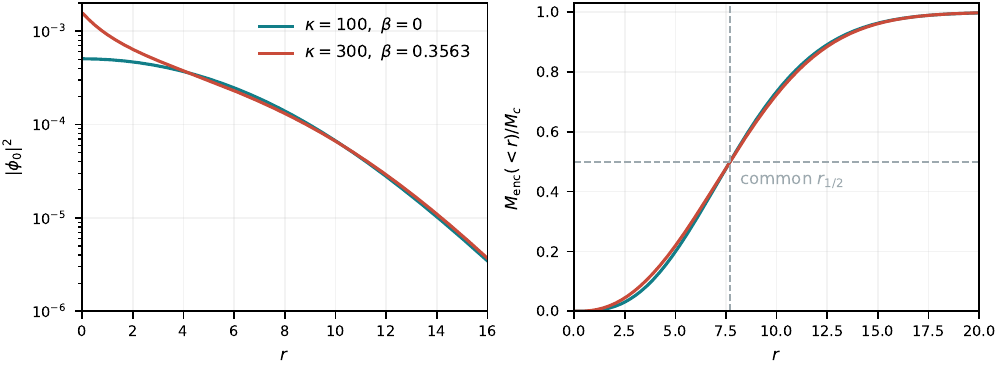}
\caption{Two equilibrium ULDM cores with the same dimensionless half-mass radius at fixed
$\Mc$ and $\mphi$. Their density and enclosed-mass profiles $M_{\rm enc}(<r)/M_c$ differ; the
frequency ratios are $R_{\rm QM}=1.153919$ for $(\kappa,\beta)=(100,0)$ and $0.966004$ for $(300,0.3562740)$. The same radius therefore admits opposite mode orderings.}
\label{fig:matched}
\end{figure*}

Combining equilibrium and oscillation measurements to constrain particle parameters was proposed for isolated solitons in Ref.~\cite{Indjin2024}. Here we ask whether matching a single structural quantity even preserves the ordering of the two fundamentals. The moment of inertia cancels from the trial frequency ratio in Eq.~\eqref{eq:nonaffinity}. The ordering depends instead on the balance of contact and kinetic energies and on the unequal radial relaxation of the two modes. A radius alone fixes neither. To isolate this effect, we compare cores with the same half-mass radius at fixed $M_c$ and $m_\phi$, varying the repulsion and central attraction together. The core with $(\kappa,\beta)=(100,0)$ has $R_{\rm QM}=1.153919$, whereas the core at $(300,0.3562740)$ with the same half-mass radius has $R_{\rm QM}=0.966004$. The dimensionless frequency pairs $(\wM,\wQ)$ are approximately $(0.030724,0.035453)$ and $(0.0410,0.0396)$, respectively. The radius is the same, yet even the order of the oscillations has changed (Fig.~\ref{fig:matched}).

The reason is visible in the density profiles: the enclosed-mass curves agree at one radius, but the density profiles differ, including a factor $3.1$ in their central densities. Matching the central density instead at $(300,0.14499)$ gives $R_{\rm QM}=0.98631$, still reversed relative to $(100,0)$, and half-mass radii differing by $22\%$. These examples show why a reduced description based solely on the half-mass radius or the central density cannot reproduce the spectrum: it loses the equilibrium shape, the balance of restoring energies and the freedom of radial motion.

\section{Astrophysical scales and gravitational signatures}\label{sec:scales}

The spectrum predicts characteristic timescales, not signal amplitudes. The breathing motion redistributes mass between shells and changes the gravitational force on an embedded tracer, but a fully enclosed mass-conserving core has no varying exterior monopole. A quadrupole changes the exterior gravitational field as well. These distinct signatures motivate the following comparison of periods with the allowed equilibrium mass distributions.

\subsection{Collective periods and equilibrium constraints}

The physical angular frequency and period of a mode are
\begin{equation}
\omega=\frac{\hat\omega}{T_0}=\frac{G^2M_c^2m_\phi^3}{\hbar^3}\hat\omega,
\qquad P=\frac{2\pi T_0}{\hat\omega}.
\end{equation}
Let $\rho_{{\rm c},\rm phys}=M_c\rho_{\rm c}/L_0^3$ be the physical central density of the isolated core and $\omega_{{\rm d},\rm phys}=\hat\omega_{\rm d}/T_0$. The weak-pinning result in physical units is
\begin{equation}
\lim_{\beta\to0^+}\frac{\omega_{{\rm d},\rm phys}^2}{\beta}=\frac{4\pi G}{3}\rho_{{\rm c},\rm phys},\quad \beta=\frac{M_\bullet}{M_c}.\label{eq:dipphysical}
\end{equation}
The limit is taken at fixed isolated-core parameters. In the weak-pinning limit the dipole probes the central density as well as the mass ratio; at finite $\beta$ the full mode frequency is required. For a fixed dimensionless solution, let the superscript $(0)$ denote reference physical parameters and $a_s$ the particle scattering length. Consider the mass ratios $s=M_c/M_c^{(0)}$ and $\eta=m_\phi/m_\phi^{(0)}$. The periods scale as $s^{-2}\eta^{-3}$ and physical radii as $s^{-1}\eta^{-2}$. Maintaining fixed $(\kappa,\beta)$ requires $M_\bullet=\beta M_c$, $g/g^{(0)}=s^{-2}\eta^{-2}$, or $a_s/a_s^{(0)}=s^{-2}\eta^{-1}$. Such a rescaling is not a scan of one fixed particle model. Eliminating the boson mass yields the periods $P_a$ for breathing ($a=M$) and quadrupole ($a=Q$)
\begin{equation}
P_a=\frac{2\pi}{\hat\omega_a r_{1/2}^{3/2}}
\sqrt{\frac{r_{1/2,\rm phys}^3}{GM_c}},\qquad a=M,Q .
\label{eq:perioddensity}
\end{equation}
A rapid oscillation requires a high mean density for a fixed dimensionless configuration. This explains the tension with limits on extended mass around a BH: a more compact core can oscillate more rapidly but may no longer fit the observed gravitational potential.

Core--halo relations with a central SMBH, including repulsive bosons, have been studied in Ref.~\cite{Chavanis2020CoreHalo}. BH-induced compression has also been proposed as a mechanism for dense lensing perturbers in noninteracting fuzzy dark matter~\cite{OguriKubo2026}. Neither calculation establishes the collective-mode ordering studied here. For scale, take two historical core--halo normalizations following the free-field prescription in Ref.~\cite{Davies2020}, but impose $\kappa=300$. Table~\ref{tab:normalizations} lists two illustrative rescalings, not interacting galaxy fits. Their purpose is to test whether extended cores can oscillate on orbital-monitoring timescales, and whether compressing them to shorten the periods is compatible with the measured mass distribution. Here $M_\odot$ is the solar mass, pc the parsec, and Myr a million years.
\begin{table}[tbp]
\centering
\caption{Reference physical normalizations, both on the reversed-ordering side.}
\label{tab:normalizations}
\begin{tabular}{lcc}\toprule
 & Milky Way & M87\\\midrule
$M_c/M_\odot$ & $1.25\times10^7$ & $9.14\times10^9$\\
$m_\phi c^2$ (eV) & $10^{-20}$ & $8\times10^{-23}$\\
$\beta$ &0.322&0.711\\
$r_{1/2,\rm phys}$ (pc)&5.41&90.3\\
$P_M$ (Myr)&0.386&0.847\\
$P_Q$ (Myr)&0.398&0.894\\
$R_{\rm QM}$&0.9686&0.9471\\\bottomrule
\end{tabular}
\end{table}
Writing the enclosed core mass as $M_{\rm enc}(<r_{\rm phys})$ when the aperture is expressed in physical units, its small-radius behavior follows from the cusp in Eq.~\eqref{eq:cusp}:
\begin{equation}
\frac{M_{\rm enc}(<r_{\rm phys})}{M_c}
=\frac{4\pi}{3}\rho_{\rm b}(0)r^3\left[1-\frac32\beta r+\mathcal{O}(r^2)\right].
\label{eq:aperture}
\end{equation}
In the Milky Way scaling it gives $0.22M_\odot$ inside $0.01$ pc ($r=0.0146$), consistent with an independent cusp-resolved integration ($0.221M_\odot$). On the scale of the whole core, however, the enclosed mass inside $4.2$ pc is $3.93\times10^6M_\odot$, about $28\%$ of the published nuclear-cluster Jeans mass estimate of $1.4^{+0.6}_{-0.7}\times10^7 M_\odot$ at an effective radius of $4.2$ pc \cite{Feldmeier2014}. A joint dynamical fit would have to refit the luminous component. For M87 the full profile, rather than the small-$r$ expansion, is needed at $10$ pc ($r=0.685$). The chosen mass lies in the excluded free-field interval of Ref.~\cite{Davies2020}; neither that bound nor Lyman-$\alpha$ bounds can be transferred without reconsidering the interacting cosmology.

\begin{figure*}[t]
\centering
\includegraphics[width=0.75\textwidth]{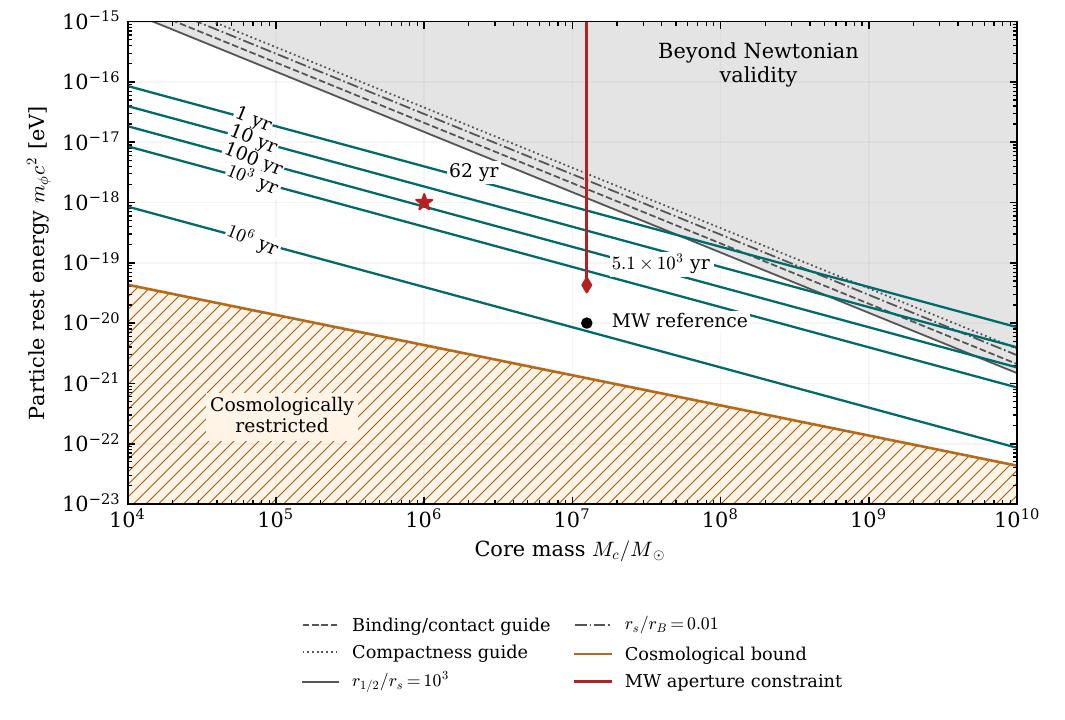}
\caption{Quadrupole oscillation period across core mass $M_c$ and particle rest energy $m_\phi c^2$, for the fixed dimensionless configuration $(\kappa,\beta)=(300,0.322)$. Teal contours show constant periods in years, decreasing toward larger masses; breathing periods are about $3\%$ shorter. The grey region indicates where relativistic effects may become important, and the hatched region is cosmologically restricted by bounds on repulsive scalar self-interactions (Appendix~\ref{app:physical}). The black dot marks the Milky Way reference configuration. On the red constant-core-mass line, the diamond marks the enclosed-mass constraint within $0.01$ pc, with $P_Q\simeq5.1\times10^3$ yr; the red segment above it exceeds that mass constraint. The star marks a shorter-period example with $P_Q\simeq62$ yr. The black-hole mass $M_\bullet=\beta M_c$ and microscopic self-interaction vary across the plane, as specified in Appendix~\ref{app:physical}.}
\label{fig:physicalperiods}
\end{figure*}

The small aperture is particularly informative because the period decreases as the core contracts, while the mass in that aperture rises. On the fixed-$M_c$ Milky Way slice, increasing $m_\phi c^2$ to $3\times10^{-19}$ eV formally gives $P_Q=14.8$ yr and a half-mass radius of $0.00601$ pc. But it places $1.12\times10^7M_\odot$ inside $0.01$ pc. At an illustrative aperture marker $M_{\rm enc}(<0.01\,\mathrm{pc})=1200M_\odot$, the full profile instead gives $m_\phi c^2=4.27\times10^{-20}$ eV and $P_Q\simeq5.1\times10^3$ yr. The marker is motivated by the $1\sigma$ extended-mass constraint for the profile families in Ref.~\cite{Gravity2024}, not a new confidence limit for a ULDM core. Thus on this fixed-dimensionless-profile slice, shortening the period to decades conflicts with the illustrative aperture constraint; the result is not an exclusion of all interacting cores. Figure~\ref{fig:physicalperiods} extends this comparison to other core and particle masses. Increasing either mass shortens the period but also increases the compactness. At the opposite extreme, very light particles require stronger microscopic repulsion to maintain the same dimensionless configuration, which can conflict with cosmological limits on self-interactions. The figure separates these two restrictions from the Milky Way aperture constraint. The comparison identifies the mass scales at which the Newtonian calculation and cosmological self-interaction bounds can be considered together.

\subsection{Excitation and gravitational signatures}

A mode has to be excited before its period can be measured. A distant point mass $M_p$ at distance $D$ produces the leading quadrupole tide with $\hat{\mathcal E}=2(M_p/M_c)(L_0/D)^3$. For slow forcing, the induced moment is
\begin{equation}
\frac{D_{2,\rm phys}}{M_cL_0^2}=2\hat\chi_2(0)\frac{M_p}{M_c}
\left(\frac{L_0}{D}\right)^3 .\label{eq:distantdriver}
\end{equation}
This requires $D$ outside the effective support and $\hat\Omega\ll\hat\omega_Q$. A slow tide produces a quasi-static shape change rather than a persistent free oscillation. A nonadiabatic encounter or forcing near a quadrupole pole can produce oscillations. A breathing mode, by contrast, needs a driver other than a regular distant vacuum tide, such as matter entering the core, accretion or nonlinear excitation \cite{Chiang2021}. The amplitudes depend on the source history and damping.

There is another distinction, important for an observer. The spherical field at radius $r_{\rm phys}$ depends only on the enclosed mass. A breathing oscillation moves mass between radial shells, but cannot change the total core mass. A star far outside the oscillating core therefore sees no independent oscillating monopole, up to its exponentially suppressed tail. An interior tracer---a star or pulsar whose orbit samples the varying enclosed mass---is needed for an appreciable direct breathing-mode force signal. This statement concerns orbital forces, not all possible clock or photon-propagation effects. The quadrupole instead has a far-field potential $-GD_{2,\rm phys}(t)P_2/r_{\rm phys}^3$, and can exert orientation-dependent forces outside the core. An interior orbit samples the entire radial transfer in Fig.~\ref{fig:tidal}. An embedded tracer cannot itself be modeled as the distant source in Eq.~\eqref{eq:distantdriver}.

Measuring the reversal requires separating the two angular signatures in one system. A frequency ratio alone cannot determine both $\kappa$ and $\beta$. Near the crossing, a hypothetical one-percent measurement of $R_{\rm QM}$ would constrain $\kappa$ to about $8$--$10\%$ if $\beta$ were known, whereas an unknown $\beta$ introduces a substantial degeneracy (see the Supplemental Material~\cite{Supplemental}). An orbital resonance would instead require an orbital frequency combination to match a mode with nonzero gravitational overlap. Stellar orbits constrain extended mass \cite{Gravity2024,Yu2026S2}, and pulsar timing provides a complementary gravitational probe \cite{Hu2023,Yu2025Pulsar}. Over a 20-yr baseline the reference quadrupoles advance by only $3.15\times10^{-4}$ and $1.41\times10^{-4}$ radians for the Milky Way and M87. A quasi-static mass or tidal constraint is therefore more promising for these rescalings than a measurement of the free periods.

Closely orbiting pulsars around stellar- or intermediate-mass BHs may offer useful tracers, provided the core density is high enough for short periods. A quantitative prediction requires an allowed core profile, a source of excitation, damping rates and a model of the orbital or timing response. The same considerations apply to stars, gas and masers in other nuclei.

\section{Conclusions}

The spectrum of a self-interacting ULDM core reflects the forces supporting it against gravity. Contact repulsion directly stiffens a spherical contraction but leaves the contact energy invariant under a volume-preserving trial deformation. The virial relation gives the trial crossing at $U=T$. Central attraction compresses the equilibrium and can reverse the breathing--quadrupole ordering at couplings for which the isolated core has the opposite order. Radial readjustment shifts the crossing to $\beta_c=0.0570\pm0.0002$ (numerical bracket) and $U/T\simeq1.32$ at $\kappa=300$. The linear-recoil selection rule, also obtained in Ref.~\cite{Chaika2026}, confines recoil to the dipole sector, so the crossing survives on the same spherical background.

The broken translational symmetry provides a connection between the dipole frequency and the core's central density. The rigid-displacement law and relative-motion reduced-mass factor agree with Ref.~\cite{Chaika2026}; the additional result here is that the rigid-displacement frequency is a strict upper bound at positive BH mass. Even when the BH dominates the equilibrium, the lowest dipole need not resemble a rigid translation: in the noninteracting Coulomb limit its squared frequency approaches $27/256$ of the bound.

A gravitational quadrupolar tide selects the shape modes. The total oscillator strength is fixed by the core inertia and its mean squared frequency equals the trial quadrupole frequency squared. The static susceptibility is bracketed by the trial-deformation response and the estimate based on the lowest quadrupole. It remains smooth through the crossing. The interior gravitational field contains information beyond the integrated quadrupole, and cores with the same half-mass radius or central density can have opposite mode orderings. The spectrum thus complements measurements of the equilibrium mass profile by distinguishing cores that are structurally similar but supported by different balances of forces.

The density-stiffness and flow-inertia formulation extends to other spherical potentials by recomputing the equilibrium and the corresponding response operators. For the galactic examples considered here the free periods are too long for present orbital or timing baselines. The illustrative Milky Way rescaling shows the competing requirements of a short period and an acceptable enclosed mass. A quasi-static gravitational constraint is more relevant for these extended cores than a measurement of their free periods.

We have treated a conservative Newtonian condensate; the relativistic horizon and microscopic corrections to the mean-field theory lie outside its scope \cite{Bekenstein1995,HerdeiroRadu2015,Bucciotti2023,Annulli2020}. Quantum-field-theoretic loops are not required for the leading mean-field spectrum; quantum depletion, particle production and corrections to the contact interaction may affect its applicability. The excitation and lifetime of the modes, together with BH recoil in the dipole sector, determine whether this spectral information can be recovered in viable host systems.

\appendix
\numberwithin{equation}{section}

\section{Physical scales and applicability}\label{app:physical}

Physical rescaling changes the periods, coupling and BH mass. We assess the weak-field and nonrelativistic conditions independently of core formation and survival. Define the gravitational couplings $\alpha_c=G\Mc\mphi/(\hbar c)$ and $\alpha_\bullet=\beta\alpha_c$, the BH Schwarzschild radius $r_s=2GM_\bullet/c^2$, and its inner Coulomb length $r_B\sim L_0/\beta$. Figure~\ref{fig:physicalperiods} illustrates the rescaling and conditional validity guides.

\begin{table}[htbp]
\caption{Weak-field and nonrelativistic conditions for the two illustrative
$\kappa=300$ cores. The central contact term is evaluated using the
cusp-constrained numerical profile. The maximum in the final row is taken over radius. These numbers test the Newtonian
approximation, not survival against horizon absorption or host-specific
formation.}
\label{tab:valid}
\centering\small
\begin{tabular}{lcc}
\toprule
 & Milky Way & M87 \\
\midrule
$\beta$&0.322&0.711\\
$L_0$&$0.684\,{\rm pc}$&$14.61\,{\rm pc}$\\
$r_{1/2,\rm phys}$&$5.41\,{\rm pc}$&$90.3\,{\rm pc}$\\
$\alpha_c$&$9.35\times10^{-4}$&$5.47\times10^{-3}$\\
$G\Mc/(r_{1/2,\rm phys}c^2)$&$1.11\times10^{-7}$&$4.85\times10^{-6}$\\
$r_{1/2,\rm phys}/r_s$&$1.40\times10^7$&$1.45\times10^5$\\
$\alpha_c^2|\hat\mu|$&$8.36\times10^{-8}$&$4.59\times10^{-6}$\\
$\max(\alpha_c^2\kappa\phi_0^2)$&$3.45\times10^{-7}$&$4.19\times10^{-5}$\\
\bottomrule
\end{tabular}

\end{table}

The large occupation of the core amplifies the importance of even a minute two-body scattering length. For a contact interaction with scattering length $a_s$, let $N=M_c/m_\phi$ be the particle number. The coupling in the scaled GPP equations is
\begin{equation}
\kappa=\frac{4\pi G a_s \Mc^2\mphi}{\hbar^2}
=\frac{4\pi G a_s\mphi^3 N^2}{\hbar^2},
\qquad N=\frac{\Mc}{\mphi}.
\label{eq:appscattering}
\end{equation}
At fixed particle mass the dimensionless competition between contact repulsion and self-gravity thus depends on the scattering length multiplied by $N^2$. A tiny microscopic cross section does not imply a negligible collective pressure. At $\kappa=300$ the Milky Way and M87
illustrations require, respectively,
$a_s=3.61\times10^{-76}\,{\rm m}$ and
$8.44\times10^{-80}\,{\rm m}$, with identical-boson scattering cross section $\sigma=8\pi a_s^2$ giving
$\sigma/\mphi=1.8\times10^{-93}$ and
$1.3\times10^{-98}\,{\rm cm^2\,g^{-1}}$.
For a real scalar field $\varphi$ with potential energy density $V$ and quartic coupling $\lambda_{4!}$ in the convention
$V\supset\lambda_{4!}\varphi^4/4!$, the convention
$V\supset\lambda_{\rm C}\varphi^4/4$ used in
Refs.~\cite{Cembranos2018,AghaieLi2026} has
$\lambda_{\rm C}=\lambda_{4!}/6$, and
\begin{equation}
\lambda_{\rm C}=\frac{4\kappa\hbar c}{3G\Mc^2}.
\label{eq:mapcoupling}
\end{equation}
Repulsion also affects the growth of cosmological density perturbations: the associated pressure suppresses structure on small scales. Measurements of the cosmic microwave background and large-scale structure therefore constrain the quartic coupling in scalar dark-matter cosmologies \cite{Cembranos2018,AghaieLi2026}. To illustrate this restriction, the orange boundary in Fig.~\ref{fig:physicalperiods} uses the approximate benchmark $\lambda_{\rm C}\lesssim1.38\times10^{-4}(m_\phi c^2/{\rm eV})^4$. This is an illustrative power-law guide, not a new cosmological likelihood or a universal exclusion. At fixed $\kappa$, Eq.~\eqref{eq:mapcoupling} implies $\lambda_{\rm C}\propto M_c^{-2}$; equating this to the benchmark gives the boundary $m_\phi\propto M_c^{-1/2}$. Below it the required quartic coupling exceeds the benchmark. Its applicability depends on the scalar abundance and cosmological evolution assumed in deriving such limits. The naturalness of an ultralight scalar is a separate particle-physics question.

Table~\ref{tab:valid} checks the Newtonian regime for the reference cores. A necessary weak-field
requirement is $\alpha_c^2/r_{1/2}\ll1$, while the
nonrelativistic binding and mean-field requirements are
$\alpha_c^2|\hat\mu|\ll1$ and
$\alpha_c^2\kappa\phi_0^2\ll1$ where the density is
appreciable. The inner Coulomb and horizon scales satisfy
$r_s/L_0=2\beta\alpha_c^2$ and $r_s/r_B\sim2\alpha_\bullet^2$. The grey region in Fig.~\ref{fig:physicalperiods} starts where the adopted size criterion $r_{1/2,\rm phys}/r_s\geq10^3$ fails; the other lines show additional weak-field and nonrelativistic guides. These are conservative diagnostics rather than sharp relativistic boundaries. They test the approximation, not whether the core exists. For a mode of damping rate $\Gamma$ and period $P$, longevity requires $\Gamma P\ll1$. Computing $\Gamma$ requires the collective mode and an
absorbing horizon boundary condition in the same problem
\cite{Annulli2020,Bucciotti2023}.

A dynamical mass measurement near the BH probes only the mass inside the tracer orbit, not the total mass of an extended core. At the same fixed core mass, repulsion reduces the central enclosed mass
in the M87 scaling from $1.48\times10^9\,M_\odot$ at
$\kappa=0$ to $6.42\times10^8\,M_\odot$ at $\kappa=10$,
and to $3.51\times10^7\,M_\odot$ at $\kappa=300$, inside
$10\,{\rm pc}$. The decrease agrees with the trend for interacting configurations~\cite{Chakrabarti2022}. For the Milky Way example,
$M_{\rm enc}(<0.01\,{\rm pc})=0.221\,M_\odot$,
well below the historical extended-mass scale of
$1200\,M_\odot$ quoted for S-star orbit modeling
\cite{Gravity2024}; the apertures and density profiles are not
identical, so this comparison is illustrative.

\section{Numerical validation of the collective spectrum}\label{app:num}

The stationary and BdG equations are solved with second-order radial differences and the isolated gravitational Green function, imposing the cusp and projecting out the monopole phase mode. The numerical domain has dimensionless radius $R_{\rm box}$ (physical radius $L_0R_{\rm box}$) and radial spacing $h$; at its exterior $p_\ell'+\ell p_\ell/R_{\rm box}=0$. Refinement supports Eq.~\eqref{eq:targetcrossings}, the dipole and tidal bounds, and both matched-profile reversals. The direct unsquared BdG calculation and reconstructed eigenpair residuals provide additional checks on the numerical spectrum. The algorithms, convergence data and literature comparisons are given in the Supplemental Material~\cite{Supplemental}.

\section{Limiting regimes and comparison with earlier work}\label{app:bench}

Strong BH attraction leads toward the gravitational analogue of atomic levels, whereas strong repulsion supports a pressure-dominated bulk. The dilute exterior approaches the single-particle regime.

\subsection{The strong-pinning spectrum}

When the BH dominates and contact repulsion is absent, the core is essentially a condensate in an external Coulomb potential. The excitation need not resemble a rigid displacement. At $\kappa=0$ and $\beta\gg1$ the hydrogenic $1s$ core has $\rho_{\rm b}(0)\to\beta^3/\pi$ and the lowest dipole is the $1s\to2p$ excitation, $\wdip\to3\beta^2/8$. Equation~\eqref{eq:dbound} then gives the limiting ratio $27/256$.

A strong BH also compresses the core, so even a small contact coupling can remain important. To retain this competition, take $\beta\to\infty$ at fixed $\gamma=\kappa\beta$ and set $\xi=\beta r$ and
$\phi_0(r)=\beta^{3/2}\mathcal F(\xi)$, defining the rescaled radial field $\mathcal F$. At unit mass the kinetic and BH energies scale
as $\beta^2$, the contact energy as $\gamma\beta^2$, and self-gravity as
$\beta$. Let $\bar\mu$ and $\Omega_a$ denote the leading rescaled chemical potential and mode frequencies, respectively:
\begin{equation}
\hat\mu=\beta^2\bar\mu(\gamma)+\mathcal{O}(\beta),\qquad
\hat\omega_a=\beta^2\Omega_a(\gamma)+\mathcal{O}(\beta),
\end{equation}
and $R_{\mathrm{QM}}\to\Omega_Q(\gamma)/\Omega_M(\gamma)$ with relative corrections
$\mathcal{O}(\beta^{-1})$. Quantum pressure remains leading in this limit. If a simple
crossing survives in the limiting scaled problem at critical coupling $\gamma_c$, the corresponding crossing branch satisfies $\lim_{\beta\to\infty}\beta\kappa_c(\beta)=\gamma_c$.
The numerical continuation is consistent with this scaling but does not yet determine $\gamma_c$.

\subsection{The repulsive bulk limit}

Far from the cusp and the outer low-density region, a sufficiently repulsive core can balance gravitational attraction predominantly with contact pressure. The Thomas--Fermi approximation isolates that mechanism. Dropping quantum pressure gives $\nabla^2\rho+(4\pi/\kappa)\rho=0$ away from the
source~\cite{Chavanis2019,Kadota2024}. The point-source condition fixes the cosine
coefficient of $r\rho$ to $\beta/\kappa$, and defining $y_s=R_{\rm TF}\sqrt{4\pi/\kappa}$ as the scaled bulk edge, unit mass gives
$\sin y_s=\beta y_s/(1+\beta)$ with $R_{\rm TF}=y_s\sqrt{\kappa/(4\pi)}$, equivalent to Eq.~(I14) of Ref.~\cite{Chavanis2019}. For
$\beta\gg1$, $y_s\to\sqrt{6/\beta}$ and $R_{\rm TF}\propto\sqrt{\kappa/\beta}$.
The TF density diverges as $\beta/(\kappa r)$ near the BH and terminates abruptly at the bulk edge. Wave dispersion regularizes the cusp and produces the exterior tail. The TF central density $\rho_{\rm c}^{\rm TF}$ can therefore be compared only at $\beta=0$. With inverse length $k=\sqrt{4\pi/\kappa}$, the bulk density is $\rho\propto\sin(kr)/kr$, truncated at $kR_{\rm TF}=\pi$, and unit mass gives
\begin{equation}
\rho_{\rm c}^{\rm TF}\big|_{\beta=0}=\frac{2}{\sqrt{\pi}\,\kappa^{3/2}} .
\end{equation}
At $\kappa=300$ this is $2.172\times10^{-4}$, compared with the converged
$1.417\times10^{-4}$.

\subsection{Exterior single-particle states}\label{app:outer}

In the dilute exterior the local contact term tends to zero and the self-gravitational response $C_\ell f=\phi_0p_\ell$ (where $p_\ell/r$ is the radial amplitude of the perturbed potential) is suppressed by the decaying equilibrium field. Here $H_\ell$ is the background radial BdG operator defined in Supplemental Eq.~\eqref{ext-eq:H}. Thus $L_+\simeq L_-\simeq H_\ell$. For the decaying positive-frequency particle component, the amplitude and phase profiles approach one another ($g_{\rm ph}\equiv u_\ell-v_\ell\simeq f$), or equivalently $v\simeq 0$ in the leading exterior single-particle equation. The perturbation then moves in the Coulomb potential $-(1+\beta)/r$ produced by the total enclosed core and BH masses. The exterior frequencies follow Eq.~\eqref{eq:coulomb}, with the quantum defect determined by matching to the inner core. For modes concentrated within the core, contact repulsion and the change in self-gravity determine the collective restoring forces together with wave dispersion and the BH potential. For weakly bound states concentrated outside it, the long-range gravitational field instead controls the leading level spacing. Each frequency belongs to a single mode matched across both regions; it does not vary with radius. Such exterior states can extend far beyond the core, even when their frequencies appear converged. 

\subsection{Comparison with published results}

For the isolated noninteracting core, the BdG frequencies lie below the individual sum-rule estimates of Ref.~\cite{Giovanazzi2001}, as required by the variational principle, and reproduce the published spectrum of Ref.~\cite{Chan2023}. Equilibrium comparisons with Refs.~\cite{Davies2020,Salasnich2025}, including independent checks of two discrepant published entries, are documented in the Supplemental Material~\cite{Supplemental}.

In the point-mass limit of Ref.~\cite{Chaika2026}, their scaled interaction coefficient $A$ and core mass $M_{DM}$ give $AM_{DM}^2=\kappa/(4\pi)$; their central mass $M_b$ gives $M_b/M_{DM}=\beta$. Their trial breathing estimates follow from Eq.~\eqref{eq:wM}: with equilibrium radius $R_0$, dilation $a=R_0/R$ for trial radius $R$, and inertia $I=CR_0^2$ ($C=3/2$ for a Gaussian or $3$ for a hydrogen-like profile), stationarity gives $\left.\partial_R^2E\right|_{R=R_0}/C=E''(1)/I$. Their fixed-$n$ ordering compares a different set of states from our fundamental crossing: the first physical breathing mode $(n_r,\ell)=(1,0)$ and lowest quadrupole $(n_r,\ell)=(0,2)$ belong to distinct principal shells (using our notation for the radial index).

At $\beta=0.25$, the monopole and dipole frequencies extracted by us from Fig.~5 of Ref.~\cite{Chaika2026} agree with our BdG calculation to nominal relative differences below $10^{-4}$, subject to discretization and figure-extraction uncertainties. Internal readjustment lowers the dipole frequency by $30$--$48\%$ relative to rigid translation, in agreement with the finite-pinning inequality. The comparison data are given in Supplemental Table~\ref{ext-tab:chaika}~\cite{Supplemental}.

\par\vspace*{1.5\baselineskip}
\section*{Data availability}
The numerical codes and data supporting the results of this work, together with the accompanying \emph{Numerical Verification Note} (PDF), are available at \url{https://github.com/SubhenduRakshit/ULDM-FixedBH}.

\section*{AI Usage}
OpenAI's ChatGPT (GPT-5.x) was used to assist with the literature survey, analytical calculations, numerical computations and manuscript preparation. Anthropic's Claude Opus was subsequently used to critically review the manuscript. All work was carried out under the guidance of the authors, who independently cross-checked the results and take full responsibility for the scientific content presented here.

\bibliographystyle{apsrev4-2}
\bibliography{references}
\end{document}


\begin{center}
{\LARGE\bfseries Supplemental Material: Analytical derivations and numerical validation}\\[0.5em]
{\large Collective modes and tidal response of a self-interacting ultralight-dark-matter core around a fixed black hole}\\[0.5em]
Manan Nigam and Subhendu Rakshit\\
December 2026
\end{center}
\noindent We derive the collective-mode and tidal-response identities used in the main article before describing their numerical validation. Equations and tables in this supplement carry an S prefix; references to the main article are identified explicitly.

\section{Equilibrium and radial perturbations}\label{app:ops}
The BH produces a sharp density gradient but not a divergent central density. Near the origin the stationary radial field obeys
$q(r)=c_0r[1-\beta r+\mathcal{O}(r^2)]$. Thus
\begin{equation}
(q')^2=c_0^2+\mathcal{O}(r),\qquad
\frac{q^2}{r}=\mathcal{O}(r),\qquad
\frac{q^4}{r^2}=\mathcal{O}(r^2),
\label{eq:nearorigin}
\end{equation}
while $\Phi_0q^2=\mathcal{O}(r^2)$. All energy integrals remain
finite. A zero-slope condition at the origin would nevertheless change the
central density, so we enforce the cusp when extrapolating numerical profiles.

A density fluctuation changes both the contact pressure and the gravitational potential generated by the core. A phase fluctuation instead generates a velocity field. To retain both in the linearized theory, we write $\hat\psi=e^{-i\hat\mu\hat t}(\phi_0+\delta\psi)$ and expand the field perturbation $\delta\psi$ and induced potential perturbation $\delta\Phi$ in one spherical harmonic. The density is real, but the condensate field is complex. Moreover, the linearized interaction terms depend on both $\delta\psi$ and its complex conjugate: a single Fourier component of the field is therefore not sufficient in general. The two components with opposite frequency signs describe a single collective mode, rather than two independent oscillations. At dimensionless angular frequency $\hat\omega$, the radial field amplitudes are $u_\ell,v_\ell$, and $p_\ell$ denotes the radial potential amplitude. A star and c.c. denote complex conjugation:
\begin{align}
\delta\psi&=\frac{u_\ell(r)}{r}Y_{\ell m}e^{-i\hat\omega \hat t}
           +\frac{v^*_\ell(r)}{r}Y^*_{\ell m}e^{i\hat\omega^*\hat t},\\
\delta\Phi&=\frac{p_\ell(r)}{r}Y_{\ell m}e^{-i\hat\omega \hat t}+\text{c.c.},
\end{align}
so that the positive-frequency density amplitude is $\phi_0(u_\ell+v_\ell)Y_{\ell m}/r$.
Linearizing Eq.~\eqref{ext-eq:gpp} gives the radial BdG equations, with $H_\ell$ the background radial operator and $B$ the local contact term specified below,
\begin{align}
\hat\omega u_\ell&=H_\ell u_\ell+Bv_\ell+\phi_0p_\ell,\label{eq:bdg1}\\
-\hat\omega v_\ell&=H_\ell v_\ell+Bu_\ell+\phi_0p_\ell,\label{eq:bdg2}\\
\Big[\frac{d^2}{dr^2}-\frac{\ell(\ell+1)}{r^2}\Big]p_\ell
  &=4\pi\phi_0(u_\ell+v_\ell),\label{eq:bdg3}
\end{align}
with
\begin{equation}
H_\ell=-\frac12\frac{d^2}{dr^2}+\frac{\ell(\ell+1)}{2r^2}+\Phi_0-\frac{\beta}{r}
       -\hat\mu+2\kappa\phi_0^2,\qquad B=\kappa\phi_0^2 .
\label{eq:H}
\end{equation}
The off-diagonal contact term $B$ arises because a density fluctuation changes the local mean-field potential acting on the condensate. The same fluctuation also changes the gravitational potential, but its effect is nonlocal: a change of density at one radius influences the motion at other radii. Both field amplitudes thus contribute to the same gravitational source in Eq.~\eqref{eq:bdg3}. The BH supplies an external potential; only the density of the core sources the perturbed gravitational field. Holding the BH fixed does not freeze the gravitational field of the core. The potential produced by each angular multipole must match the vacuum multipole outside its source. Equation~\eqref{eq:bdg3} is therefore solved with the Green function regular at the origin and satisfying the isolated exterior condition. For $\ell=0$ the reduced potential tends to a constant, which vanishes for the mass-conserving perturbations considered here. Write $r_<=\min(r,s)$ and $r_>=\max(r,s)$ for the smaller and larger radii, respectively; the radial Green function is
\begin{equation}
\begin{split}
G_\ell(r,s)&=-\frac{r_<^{\ell+1}}{(2\ell+1)\,r_>^{\ell}},\\
p_\ell&=4\pi\!\int_0^\infty\! G_\ell\,\phi_0(u_\ell+v_\ell)\,ds ,
\end{split}
\label{eq:green}
\end{equation}
Outside the source, the reduced potential approaches $p_\ell\propto r^{-\ell}$. The two branches of the Green function describe the regular interior field and the decaying exterior multipole, with the physical potential obtained by dividing by $r$. The integral includes the gravitational response of all radial shells, not only those near the point at which the force is evaluated.

The sum $f=u_\ell+v_\ell$ determines the density perturbation, while the difference $g_{\rm ph}=u_\ell-v_\ell$ determines the phase perturbation for a real-frequency mode. In what follows, the sector index on $u$ and $v$ is suppressed. The self-gravity response operator acts as $C_\ell f=4\pi\phi_0\int G_\ell\phi_0f\,ds$. With the reduced radial phase and density operators (suppressing the sector index),
\begin{equation}
L_-=H_\ell-B,\qquad L_+=H_\ell+B+2C_\ell ,
\label{eq:Lpm}
\end{equation}
Eqs.~\eqref{eq:bdg1}--\eqref{eq:bdg3} reduce to $L_-g_{\rm ph}=\hat\omega f$ and
$L_+f=\hat\omega g_{\rm ph}$.

To see the mechanical meaning of these operators, use a real, unit-normalized spherical harmonic $\mathcal Y_{\ell m}$ and real radial amplitudes $\eta_{\rm R},\eta_{\rm I}$:
\[
\delta\psi=\frac{\eta_{\rm R}+i\eta_{\rm I}}{r}\mathcal Y_{\ell m}.
\]
To first order the density and phase changes are $\delta\rho=2\phi_0 \eta_{\rm R}\mathcal Y_{\ell m}/r$ and $\delta S=\eta_{\rm I}\mathcal Y_{\ell m}/(r\phi_0)$, respectively. The phase gradient is the velocity. Separating real and imaginary parts of the GPP equation gives
\[
\frac{\partial \eta_{\rm R}}{\partial\hat t}=L_-\eta_{\rm I},\qquad
\frac{\partial \eta_{\rm I}}{\partial\hat t}=-L_+\eta_{\rm R} .
\]
A phase gradient redistributes the mass, while the resulting density deformation changes the local chemical potential and drives the phase. For a stable real-frequency mode with real radial functions one has $\eta_{\rm R}=f\cos(\hat\omega\hat t)$ and $\eta_{\rm I}=-g_{\rm ph}\sin(\hat\omega\hat t)$: the density and flow oscillate a quarter period apart: at maximum compression the flow vanishes, whereas at passage through equilibrium the flow is largest.

$E$ denotes the total energy in units $M_cL_0^2/T_0^2$. The real radial inner product is $\langle a,b\rangle_r=\int_0^\infty ab\,dr$ (the subscript is omitted where the radial convention is clear). The quadratic change $E_2$ of the constrained energy $E-\hat\mu\int|\hat\psi|^2d^3r$ is
\[
E_2=\langle \eta_{\rm R},L_+\eta_{\rm R}\rangle_r+\langle \eta_{\rm I},L_-\eta_{\rm I}\rangle_r .
\]
For example, expanding the contact energy gives the local quadratic terms $3\kappa\phi_0^2\eta_{\rm R}^2$ and $\kappa\phi_0^2\eta_{\rm I}^2$ in the radial integral. The change in the self-generated gravitational potential adds $2C_\ell$ in the density channel only. Equivalently,
\[
L_+-L_-=2(B+C_\ell).
\]
The contact term is repulsive, whereas the change in self-gravity lowers the energy. To see the sign explicitly, let $p_{\rm R}$ solve the radial Poisson equation with source $4\pi\phi_0\eta_{\rm R}$, so $C_\ell \eta_{\rm R}=\phi_0p_{\rm R}$ and $\delta\Phi=2p_{\rm R}\mathcal Y_{\ell m}/r$. Integration by parts gives
\[
\langle \eta_{\rm R},C_\ell \eta_{\rm R}\rangle_r=-\frac{1}{4\pi}\int_0^\infty
\left[(p_{\rm R}')^2+\frac{\ell(\ell+1)}{r^2}p_{\rm R}^2\right]dr .
\]
The contribution to $E_2$ is twice this form: the negative gravitational field energy of the density perturbation. The BH enters both operators through its external potential and the compressed equilibrium. The difference $L_+-L_-$ isolates the feedback of the contact and self-gravitational potentials.

With the canonical density and phase fields $\zeta_{\rm d}=\sqrt{2}\eta_{\rm R}$ and $\zeta_{\rm ph}=\sqrt{2}\eta_{\rm I}$, the quadratic energy is
\[
E_2=\frac12\langle \zeta_{\rm d},L_+\zeta_{\rm d}\rangle_r
       +\frac12\langle \zeta_{\rm ph},L_-\zeta_{\rm ph}\rangle_r .
\]
(In what follows, the overdot denotes a derivative with respect to $\hat t$.) Hamilton's equations are $\dot{\zeta_{\rm d}}=L_-\zeta_{\rm ph}$ and $\dot{\zeta_{\rm ph}}=-L_+\zeta_{\rm d}$, as for coupled oscillators with stiffness operator $L_+$ and inverse-inertia operator $L_-$. The stationary equation implies $L_-^{(0)}q=0$. The projector $\Pi$ removes this constant-phase direction in the monopole sector and is the identity in the other sectors. On the resulting subspace, where $L_-$ is invertible, the density equation becomes
\[
 L_-^{-1}\ddot{\zeta_{\rm d}}+\Pi L_+\zeta_{\rm d}=0 .
\]
This is the field-theory counterpart of $m\ddot x+kx=0$ for an oscillator of mass $m$, stiffness $k$, and displacement $x$. The inverse phase operator appears because a density motion requires a current consistent with the continuity equation. For a prescribed rate of density change, the phase must adjust to carry the necessary mass flux. Substituting that phase into the flow energy gives the inertia associated with the density motion. The frequency thus depends not only on the energy cost of deforming the core but also on how much matter must move to produce that deformation.

The equilibrium equation eliminates the undifferentiated phase contributions to the energy. In fact, writing the phase fluctuation as $\delta S=\eta_{\rm I}\mathcal Y_{\ell m}/(r\phi_0)$ and using $L_-^{(0)}q=0$ gives
\[
\langle \eta_{\rm I},L_-\eta_{\rm I}\rangle_r
=\frac12\int\rho_0|\nabla\delta S|^2d^3r .
\]
This is just the kinetic energy of the induced flow. It is nonnegative and vanishes for a constant phase, which produces no flow. The operator $L_-$ thus contains the equilibrium potentials, yet the quadratic phase energy depends on them only through the equilibrium density.

The lowest mode minimizes the stiffness per unit inertia. Eliminating $g_{\rm ph}$ gives $\hat\omega^2f=L_-L_+f$. In the monopole sector mass conservation requires $\langle q,f\rangle_r=0$, but $g_{\rm ph}$ need not be orthogonal to $q$. Although $L_+$ alone need not preserve this subspace, $L_-L_+$ and $L_-^{1/2}$ do, since $L_-q=0$. On the mass-conserving subspace with the phase null direction excluded, $L_->0$. Its positive square root is $L_-^{1/2}$. With the transformed radial mode $\chi=L_-^{-1/2}f$, the squared-frequency operator $\mathsf K_\ell=L_-^{1/2}L_+L_-^{1/2}$ gives the self-adjoint problem
\begin{equation}
L_-^{1/2}L_+L_-^{1/2}\,\chi=\hat\omega^2\chi,
\qquad \chi=L_-^{-1/2}f .
\label{eq:SD}
\end{equation}
The symmetric operator makes the minimum principle explicit. For any admissible $f$ in a given sector, the lowest physical squared frequency $\hat\omega_{\min}^2$ is bounded by the stiffness-to-inertia quotient $\mathcal Q[f]$:
\begin{equation}
\hat\omega^2_{\min}\ \le\
\frac{\langle f,L_+f\rangle}{\langle f,L_-^{-1}f\rangle}\equiv\mathcal{Q}[f] .
\label{eq:rayleigh}
\end{equation}
To connect the denominator with the actual mass motion, start with a velocity field rather than a trial density. Denote the full three-dimensional operators by $\mathcal L_\pm$. For any radial function $F$, $\mathcal L_\pm[F(r)\mathcal Y_{\ell m}/r]=(L_\pm^{(\ell)}F)\mathcal Y_{\ell m}/r$. The corresponding inner product $\langle a,b\rangle_3=\int ab\,d^3r$ includes the angular integral. Let $S$ be
a smooth real velocity potential with vanishing boundary terms and put
$f_S=\mathcal L_-(S\phi_0)$. Using $\mathcal L_-\phi_0=0$,
\begin{equation}
f_S=-\left(\boldsymbol\nabla S\!\cdot\!\boldsymbol\nabla\phi_0
+\frac12\phi_0\nabla^2S\right)
=-\frac{\boldsymbol\nabla\!\cdot(\rho_0\boldsymbol\nabla S)}{2\phi_0},
\label{eq:flowlemma}
\end{equation}
so $2\phi_0f_S=-\nabla\cdot(\rho_0\nabla S)$ is the instantaneous rate of density change generated by $\bm v=\nabla S$, or the linear density change per unit displacement parameter for that flow. One integration by parts gives
\begin{equation}
\langle f_S,\mathcal L_-^{-1}f_S\rangle_3
=\langle f_S,S\phi_0\rangle_3
=\frac12\int\rho_0|\boldsymbol\nabla S|^2d^3r ,
\label{eq:flowinertia}
\end{equation}
where $\mathcal L_-^{-1}$ acts on the norm-conserving subspace, which already contains
$f_S$. The constant-phase ambiguity drops out of the inner product. The right-hand side is the kinetic energy of the flow at unit speed of the deformation parameter: the inverse phase operator measures the inertia of the distributed mass. The choices $S=z$, $S=r^2/2$, and $S=(3z^2-r^2)/4$ generate translation,
dilation, and the volume-preserving deformation, which places all three trial motions of
Sec.~\ref{ext-sec:four} of the main article in the BdG variational framework and justifies the
inertias in Eqs.~\eqref{ext-eq:wM} and \eqref{ext-eq:wQ}.

There are two physically distinct reasons for a vanishing frequency. At $\ell=0$, $L_-q=0$ expresses the invariance under a constant phase shift: it changes neither the density nor the velocity. Once the total mass is fixed, this direction is projected out rather than removed by discarding the smallest eigenvalue. At $\ell=1$ and $\beta=0$, the translational zero mode instead describes a real change of the density with no restoring stiffness. It must be retained as the physical limit of the pinned dipole.

\section{Mode normalization and variational excess}

On an exact normal mode the quotient equals its squared frequency. Its numerator is the quadratic density stiffness and its denominator the flow inertia, in the same normalization. A stable real mode of positive frequency can be normalized by $\langle f,g_{\rm ph}\rangle_r=1$. For a normal mode labeled $j$, with frequency $\hat\omega_j$, write the canonical fields using amplitudes $\zeta_{{\rm d},j}$ and $\zeta_{{\rm ph},j}$ as $\zeta_{\rm d}=\zeta_{{\rm d},j} f$ and $\zeta_{\rm ph}=\zeta_{{\rm ph},j} g_{\rm ph}$. The coupled equations give $\langle f,L_+f\rangle_r=\langle g_{\rm ph},L_-g_{\rm ph}\rangle_r=\hat\omega_j$. The mode's quadratic energy $E_{2,j}$ therefore becomes
\[
E_{2,j}=\frac{\hat\omega_j}{2}(\zeta_{{\rm d},j}^2+\zeta_{{\rm ph},j}^2).
\]
Distinct stable modes can be chosen orthogonal in the corresponding canonical pairing. This is the independent-oscillator description of linearized collective motion; the field deformation and flow are its two quadratures.

For a normalized trial state of mode sector $a$ with spectral weights $d\nu_a(\lambda)$ in
Eq.~\eqref{eq:SD}, its excess over the lowest squared frequency is
\begin{equation}
\hat\omega_{a,\mathrm{var}}^2-\hat\omega_a^2
=\int_{\lambda>\hat\omega_a^2}(\lambda-\hat\omega_a^2)
\,d\nu_a(\lambda)\geq0 .
\label{eq:ritzgap}
\end{equation}
The excess is a spectral-gap-weighted measure of the difference from the lowest radial mode; it is not the probability of finding an overtone.

\section{Dipole pinning and relaxation}

The rigid displacement has squared frequency $B_d=(4\pi/3)\beta\rho_{\rm b}(0)$ by the translation identity in the article. For a stable pinned configuration define
\begin{equation}
S_d=\wdip^2/B_d,\qquad 0<S_d<1.\label{eq:appdipsecond}
\end{equation}
The strict upper bound follows from the non-eigenvector character of rigid translation; positivity follows separately from stability. Subtracting the leading weak-pinning prediction gives the exact identity
\begin{equation}
\wdip^2-\frac{4\pi}{3}\beta\rc=\frac{4\pi}{3}\beta[\rho_{\rm b}(0)-\rc]-B_d(1-S_d).\label{eq:dipgap}
\end{equation}
The first term is the equilibrium change in rigid stiffness, and the second is the reduction due to internal deformation. For a normalized rigid trial vector $\chi_{\rm tr}$ in Eq.~\eqref{eq:SD}, with spectral measure $d\nu_{\rm tr}$, the reduction is
\begin{equation}
B_d(1-S_d)=\int_{\lambda>\wdip^2}(\lambda-\wdip^2)d\nu_{\rm tr}(\lambda).\label{eq:dipresolvent}
\end{equation}
This is a finite-pinning Ritz excess, not a perturbative coefficient. Continuity of the central density and the leading weak-pinning law imply that both factors in the article's decomposition tend to unity. No second-order expansion is needed.

\section{Breathing--quadrupole crossing and parameter response}
The equilibrium virial relation already includes compression by the BH. The displacement of the crossing from the trial criterion $U=T$ instead measures the unequal freedom of the two modes to redistribute matter radially. Define $\Delta_a=\hat\omega_{a,\rm var}^2-\hat\omega_a^2$ for $a=M,Q$. Equation~\eqref{eq:ritzgap} ensures $\Delta_a\geq0$. Subtracting the two trial squared frequencies gives
\begin{equation}
\hat\omega_M^2-\hat\omega_Q^2=\frac{18(U-T)}{5I}-(\Delta_M-\Delta_Q).
\end{equation}
At the exact crossing this becomes
\begin{equation}
\frac{U}{T}=1+\frac{5I}{18T}(\Delta_M-\Delta_Q).
\label{eq:crossrelax}
\end{equation}
Thus the shift above unity at $\kappa=300$ is a differential dynamical relaxation, not a modification of the virial balance. The observed value $U/T\simeq1.32$ implies $\Delta_M-\Delta_Q\simeq1.152T/I$ there. Using the rounded frequencies in Table~\ref{ext-tab:var} and the equilibrium energy ratios in the main text gives $(\Delta_M-\Delta_Q)/(T/I)\simeq0.842$ at $\beta=0$ and $1.857$ at $\beta=0.2$, bracketing the required $1.152$. This is a consistency check, not a proof of monotonicity. This identity does not predict a universal crossing ratio; the reductions depend on the equilibrium and the radial eigenfunctions.

Both couplings change the restoring forces and the equilibrium profile. The frequency derivatives must include both effects.
For a simple real mode, differentiation of the full (unprojected) BdG pair with respect to either parameter $p=\kappa,\beta$ gives
\begin{equation}
\partial_p\hat\omega=
\frac{\langle f,(\partial_pL_+)f\rangle_r+
\langle g_{\rm ph},(\partial_pL_-)g_{\rm ph}\rangle_r}{2\langle f,g_{\rm ph}\rangle_r},
\qquad p=\kappa,\beta.
\label{eq:sens}
\end{equation}
Applied to $F=\ln(\wQ/\wM)$, this identity gives the local slope in Eq.~\eqref{ext-eq:boundaryslope}.

The same compression of the equilibrium by the BH changes its contact energy, and a change in repulsion modifies the energy of interaction with the BH. The equilibrium response is reciprocal. Since the energy is stationary with respect to variations of the normalized profile, the first derivative with respect to either coupling receives only the explicit coupling dependence. Writing the stationary energy along the equilibrium branch as $E_{\rm eq}$, we obtain
\begin{equation}
\begin{aligned}
\partial_\kappa E_{\rm eq}&=U/\kappa,
&\partial_\beta E_{\rm eq}&=\Wb/\beta,\\
\partial_\beta(U/\kappa)&=\partial_\kappa(\Wb/\beta).
\end{aligned}
\label{eq:maxwell}
\end{equation}
Here the mixed derivative expresses how the response to either interaction depends on the other.

\subsection{Validation with an enlarged radial trial space}
The main limitation of the trial motions in Table~\ref{ext-tab:var} is that every radial shell must follow a prescribed motion. We test whether allowing shells to move differently can account for the shift of the crossing without changing angular symmetry. In the
quadratic density-channel quotient of Eq.~\eqref{eq:rayleigh}, take
$f_M^{(0)}=q/2+rq'$ and $f_Q^{(0)}=rq'-q$, with $q=r\phi_0$, and let $r_{\rm rms}^2=\int r^2q^2dr/\int q^2dr$ be the squared root-mean-square radius. Enlarge each angular trial space to $d$ functions:
$f_a^{(i)}=f_a^{(0)}(r/r_{\rm rms})^{2i}$ for $i=0,\ldots,d-1$. The monopole functions are projected away from the phase null direction.
We solve the resulting $d\times d$ generalized Ritz
problem separately for $\ell=0,2$. At $(\kappa,\beta)=(300,0.057)$ on the
$R_{\rm box}=60$, $h=0.05$ grid, the one-function ratio is $0.940206$;
the two-, three-, and four-function ratios are $1.000232$, $1.000266$,
and $1.000241$, against the same-grid BdG value $1.000011$.
At this background, adding one radial trial function captures most of the
differential mode relaxation missed by the trial-motion approximation, bringing
the predicted ratio close to BdG. This is a pointwise finding, not a claim
that two functions suffice across the parameter plane. The extra radial functions improve the estimates of the lowest modes; they do not represent separately identified overtones.
Each individual squared-frequency Ritz bound decreases as its radial
space grows. At four functions the monopole and quadrupole frequencies
remain $0.078\%$ and $0.101\%$ above their BdG values. The ratio of
two upper bounds is not necessarily monotonic: a small residual differential
error still shifts a shallow crossing. These are targeted basis checks,
not a continuum location of the crossing.
Accordingly, the Ritz offsets do not enter the uncertainty assigned to
$\beta_c$; that uncertainty comes from the directly grid-refined BdG roots.

\section{Tidal response and interior gravitational field}

A static tide probes the stiffness of the core, whereas an oscillatory tide must also accelerate its dark matter. Allowing arbitrary radial motion, let $L_+$ and $L_-$ be the stiffness and inverse-inertia operators defined in Eq.~\eqref{eq:Lpm}, the radial forcing profile $j=r^2q$, and the real perturbation $\delta\psi=f(r)P_2(\cos\theta)/(2r)$, with density amplitude normalized by $\delta\rho=\phi_0fP_2/r$. At driving frequency $\hat\Omega$ the equation is $(L_+-\hat\Omega^2 L_-^{-1})f=\hat{\mathcal E}j$, the operator analogue of $(k-m\omega^2)x=F$ for an oscillator driven by force amplitude $F$ at frequency $\omega$. Using $\int P_2^2d\Omega=4\pi/5$, it follows that
\begin{align}
\hat\chi_2(0)&=\frac{4\pi}{5}\langle j,L_+^{-1}j\rangle_r,\label{eq:chiexact}\\
\hat\chi_2(\hat\Omega)&=\frac{4\pi}{5}
\left\langle j,[L_+-\hat\Omega^2 L_-^{-1}]^{-1}j\right\rangle_r .\label{eq:chidynamic}
\end{align}
To obtain the spectral representation, diagonalize the squared-frequency operator $\mathsf K_2$ of Eq.~\eqref{eq:SD}. Its spectral variable is $\lambda=\hat\omega^2$. The normalized positive measure $d\nu(\lambda)$ is the spectral measure of $L_-^{1/2}j$, divided by its squared norm $5I/(4\pi)$. The flow identity gives $L_-^{(2)}j=-2(rq'-q)$ and $\langle j,L_-j\rangle_r=5I/(4\pi)$. Thus
\begin{equation}
\hat\omega_{Q,\rm var}^2=\int\lambda d\nu,\qquad
\frac{\hat\chi_2(\hat\Omega)}{I}=\int\frac{d\nu(\lambda)}{\lambda-\hat\Omega^2}.
\label{eq:tidalspectral}
\end{equation}
The first identity follows because the forcing profile generates the prescribed shear; the second follows by inserting the spectral resolution of $\mathsf K_2$ in Eq.~\eqref{eq:chidynamic}. At zero driving frequency, convexity of $1/\lambda$ gives the lower bound in Eq.~\eqref{ext-eq:chibounds}; the upper bound follows from $\lambda\geq\hat\omega_Q^2$.

The induced potential per unit tide is
\begin{equation}
\begin{aligned}
\frac{\delta\Phi_{\rm ind}}{\hat{\mathcal E}P_2}&=\frac{p_2(r)}{r\hat{\mathcal E}},\\
\frac{p_2(r)}{\hat{\mathcal E}}
  &=4\pi\!\int_0^\infty\! G_2(r,s)\phi_0(s)
      [L_+^{-1}j](s)\,ds ,
\end{aligned}
\label{eq:tidaltransfer}
\end{equation}
where $p_2$ is the real $P_2$ coefficient. A distant tracer probes the integrated quadrupole, whereas an interior tracer feels the gravitational field generated by the full radial density redistribution. Outside the core,
$p_2/(r\hat{\mathcal E})\to-\hat\chi_2/r^3$. Near the center,
$p_2/r=-\hat{\mathcal E}\mathcal A_0r^2/2+\mathcal{O}(r^3)$ with
\begin{equation}
\mathcal A_0=\frac{8\pi}{5}
  \int_0^\infty\frac{\phi_0(r)[L_+^{-1}j](r)}{r^2}\,dr .
\label{eq:centralamplification}
\end{equation}

\section{Collective and exterior single-particle motion}

Contact repulsion and perturbed self-gravity mix the amplitudes $u$ and $v$ in the core. In the dilute exterior both $B$ and $C_\ell$ become negligible, so $L_+\simeq L_-$ and the excitation approaches a single-particle state (Appendix~\ref{ext-app:outer} of the main article).

\section{Numerical implementation and convergence}\label{app:numchecks}
A second-order radial difference scheme on $0<r\le R_{\rm box}$ is coupled to the
isolated gravitational Green kernel of Eq.~\eqref{eq:green}.
The background is obtained by continuation from the isolated solution and
refined with a Newton solve enforcing its normalization. We evaluate the
stationary-equation, norm, and virial residuals independently. The
self-adjoint form of Eq.~\eqref{eq:SD} determines the frequencies; the
monopole phase zero mode is excluded analytically, and signed squared
eigenvalues are retained so that an instability cannot be hidden by taking
a square root. The independent records give stationary residuals below $10^{-11}$. We also solve the original nonsymmetric $(u,v)$ eigenproblem without squaring it, using the same gravitational kernel and a sparse shifted solve. At the reference crossing backgrounds, the reconstructed density and phase amplitudes from the squared problem satisfy the original equations with relative residuals below $6\times10^{-7}$; the unsquared solutions have residuals below $4\times10^{-11}$ on the crossing grids. These values test the discrete eigenpairs, not continuum convergence.
Two distinct numerical approximations must be controlled. The distance $L_0R_{\rm box}$ must be large enough to include the relevant density and mode tails; extending it tests the effect of truncating the infinite domain. The distance between neighboring radial grid points is $L_0h$; reducing $h$ resolves the central cusp and radial variation of the mode. Neither distance is a parameter of the physical model. The standard calculation uses $R_{\rm box}=60$, $h=0.05$, with $h=0.1$ and $0.2$ and larger domains used to establish convergence. Figure~\ref{ext-fig:plane} interpolates the 90-point $R_{\rm box}=120$, $h=0.15$ survey. The circle markers come from targeted boundary calculations at $R_{\rm box}=60$ with $h=0.1$ and $0.05$. The survey determines the approximate boundary, not its precision, and does not exclude unresolved structure between grid points.

\section{Frequencies and the crossing boundary}\label{app:pinledger}

The crossing depends on a differential shift of the two frequencies, so the uncertainty in their ratio, not just the accuracy of an individual frequency, is crucial. The two nearby frequencies at $\kappa=300$ retain their ordering under refinement. At $\beta=0.05$, the breathing and quadrupole values change from
$(0.0214015,0.0214295)$ at $h=0.1$ to
$(0.0214014,0.0214292)$ at $h=0.05$; at $\beta=0.2$ they change from
$(0.0309764,0.0303481)$ to $(0.0309767,0.0303480)$.
The corresponding relative changes of $R_{\mathrm{QM}}$ are
of order $10^{-5}$ in both cases. At $\beta=0.05$ the two frequencies
shift in the same direction, whereas at $\beta=0.2$ they shift in opposite
directions; we therefore infer convergence from the measured changes, not
from an assumed common-mode cancellation. Across the three-grid resolution tests in Supplemental Table~\ref{tab:resolution},
the observed order is close to two, with larger cusp corrections in the
strongly pinned cases.

\begin{table}[tbp]
\caption{Three-grid resolution test at $R_{\rm box}=60$ for the lowest
physical branch in each listed sector. The argument of $\hat\omega(h)$ is the grid spacing. The last column is the formal $h^2$
Richardson estimate from the two finest grids. Finite-grid digits are retained
for reproducibility, not as continuum precision.}
\label{tab:resolution}
\centering\small
\begin{tabular}{ccccccc}
\toprule
$\kappa$&$\beta$&$\ell$&$\hat\omega(0.2)$&$\hat\omega(0.1)$&$\hat\omega(0.05)$&$\hat\omega(h\!\to\!0)$\\
\midrule
1  &0.2&0&0.1536892&0.1535286&0.1534885&0.153475\\
1  &0.2&1&0.1034274&0.1031585&0.1030919&0.103070\\
1  &0.2&2&0.2181332&0.2175898&0.2174550&0.217410\\
10 &0.8&0&0.3774293&0.3783051&0.3785309&0.378606\\
10 &0.8&1&0.2963605&0.2973859&0.2976513&0.297740\\
10 &0.8&2&0.4570135&0.4577166&0.4579017&0.457963\\
100&3  &0&0.4978013&0.4988314&0.4991194&0.499215\\
100&3  &1&0.3406720&0.3415550&0.3418017&0.341884\\
100&3  &2&0.4860191&0.4869371&0.4871980&0.487285\\
\bottomrule
\end{tabular}

\end{table}

At $\kappa=300$ the production roots for $h=0.1$ and $0.05$ were
$0.0571274$ and $0.0570606$. A direct unsquared BdG solve gives
$0.05712741$, $0.05706076$, and $0.05704410$ at $h=0.1$, $0.05$, and $0.025$ ($R_{\rm box}=60$). The ratio of successive root differences is $4.00$; the finest pair gives the formal Richardson estimate $0.05703854$, consistent with the production estimate $0.0570383$. At $R_{\rm box}=80$, the $h=0.025$ root is $0.05706898$. These grid and domain changes support the conservative result $\beta_c=0.0570\pm0.0002$. This is a numerical uncertainty bracket, not a statistical confidence interval.
At stronger pinning, the same procedure
gives $\kappa_c=74.124$ at $\beta=3$ and
$\kappa_c=34.153\pm0.002$ at $\beta=8$. The latter limiting behavior is
examined in Appendix~\ref{ext-app:bench} of the main article.

The weak-pinning law ties a dynamical observable to an equilibrium quantity, the central density at zero BH mass. Table~\ref{ext-tab:pin} tests this connection using a background calculation separate from the solver used for the BdG modes. The central density is obtained by independent adaptive collocation. With $\lambda_h$ the squared dipole frequency at grid spacing $h$, the slope is
$S^{(0)}=\lim_{h\to0}\lim_{\beta\to0}[\lambda_h(\beta)-\lambda_h(0)]/\beta$.
The supplied calculation uses $\beta=0,0.0002,0.0004,0.0008,0.0016$ at each of $h=0.1,0.05,0.025$, with $R_{\rm box}=60$. We subtract the finite-grid translation eigenvalue, extrapolate the four slopes quadratically to zero mass ratio and apply Richardson extrapolation in $h$. A linear extrapolation of the two smallest positive mass ratios changes the inferred slopes by at most $1.3\times10^{-6}$ relative. Independent continuum collocation of the isolated equilibria at $R_{\rm box}=60$ and $80$ gives the central densities in Table~\ref{ext-tab:pin}, stable to $10^{-8}$ relative under combined domain and tolerance refinement. The slope extrapolations agree with the collocation predictions to within $10^{-6}$ relative; the two successive Richardson estimates differ by at most $1.3\times10^{-6}$. These are numerical agreement diagnostics, not certified continuum errors. The Numerical Verification Note and reproduction data document both routes.
At finite pinning all twelve selected values satisfy the rigorous upper
bound of Eq.~\eqref{ext-eq:dbound}; the saturation ratios are given in Table~\ref{ext-tab:dipbound}. At $\beta=1$, the central-density cusp requires care: in the independent calculation, refinement from $h=0.1$ to $0.05$ changes the saturation ratio by less than $1\%$ at the four couplings in Table~\ref{ext-tab:dipbound}. The approximate entries show the finite-grid trend rather than a certified continuum precision. The discrete translation quotient itself converges more slowly
because of the Coulomb cusp, which is why separate density and slope checks are
required.

\section{Response of the spectrum to the parameters}\label{app:responseledger}

Changing either interaction alters both the energy cost of a density deformation and the mass flow that accompanies it. It also changes the equilibrium about which the core oscillates. To predict the slope of the crossing, the derivatives must act on the full operators, including this equilibrium response.
For a simple real mode the frequency derivative is given by Eq.~\eqref{eq:sens}, including the implicit change of the equilibrium profile.
Write $F_\beta=\partial_\beta F$ and $F_\kappa=\partial_\kappa F$. Using $F=\ln(\wQ/\wM)$ at the $\kappa=300$ crossing gives
$F_\beta=-0.181589$ and $F_\kappa=-3.7673\times10^{-4}$,
so $d\kappa_c/d\beta=-482.0$.
In the archived production calculation, finite differences agreed with the operator derivatives at better than
$8\times10^{-6}$ relative, and refinement changes the slope by less
than $0.02$. The original derivative and refinement records are unavailable; these historical precision diagnostics are not independently reproduced. The slope is indicative, not a precision result.

The reciprocal equilibrium response is given by Eq.~\eqref{eq:maxwell}.
The historical numerical mixed derivatives were reported to agree to $4.7\times10^{-6}$ relative
at $(\kappa,\beta)=(300,0.1)$. This checks the common equilibrium
response entering the frequency derivatives, rather than proving an
independent dynamical identity. The original mixed-derivative records are unavailable.

The four physical scenarios shown in Fig.~\ref{ext-fig:fourscenarios} are direct self-consistent calculations. No additive or multiplicative reconstruction of their frequencies is assumed. The horizontal axis is the actual BH mass ratio $\beta$; the $\beta=0$ edge has no BH and the $\kappa=0$ edge has no self-repulsion. Smooth curves are shape-preserving interpolants through 29 computed $\beta$ values per $\kappa$; the symbols indicate a subset, not extra solutions. The $R_{\rm box}=60$, $h=0.05$ results were checked against $h=0.1$, with a largest displayed frequency shift of $0.125\%$.

\section{Matched profiles and direct BdG comparison}
The modes remain below the continuum at the two $\kappa=300$ reference points: $\hat\mu=-0.05281$ and $-0.07888$ at $\beta=0$ and $0.2$, and the larger internal frequency is respectively $0.35$ and $0.39$ of $-\hat\mu$; the dipole at $\beta=0.2$ is at $0.18$ of this threshold.
\label{app:matchledger}

To test whether a single structural quantity controls the spectrum, the
$\kappa=300$ BH mass is tuned to match either the half-mass radius or the
central density of the $(100,0)$ core. The reference has
$R_{\mathrm{QM}}=1.153919$. Matching the dimensionless half-mass radius
$r_{1/2}$ at $\beta=0.3562740$ gives
$R_{\mathrm{QM}}=0.966004$; matching the central density at
$\beta=0.14499$ gives $0.986314$. Thus either match can leave the ordering
reversed. The half-mass radius in Fig.~\ref{ext-fig:matched} is evaluated by cumulative trapezoidal integration and the central density with the cusp condition. Applying the same quadrature to the independent discrete profiles recovers the reported radii (Numerical Verification Note). The Milky Way aperture used with Eq.~\eqref{ext-eq:aperture} lies below the first production-grid cell ($h=0.05$); cusp-resolved integration is therefore essential. The ratios
change by about $1.2\times10^{-5}$ between the two finest grids, far
below the observed ordering differences.

The unsquared BdG system independently gives $R_{\rm QM}=1.01131207$ and $0.97971767$ at the two reference equilibria on the same $R_{\rm box}=80$, $h=0.1$ grid. The four breathing and quadrupole frequencies agree with the self-adjoint calculation to within $3\times10^{-8}$ relative. Both methods use the same discrete equilibrium and gravitational kernel, so this comparison checks the reduction and eigenvalue calculation, not the continuum limit. The earlier nonlinear evolution is not used as quantitative evidence here: its time series and fit records are unavailable. Its results and limitations are retained in the Numerical Verification Note.

\section{Checks of the static tidal calculation}
A tidal calculation must resolve both the integrated quadrupole and the induced curvature near the origin, since the latter governs forces on interior tracers. The five static solutions in Table~\ref{ext-tab:tide} use $R_{\rm box}=60$, $h=0.05$. Halving $h$ from $0.1$ changes the susceptibility by at most $1.2\times10^{-4}$ relative; extending $R_{\rm box}$ from $60$ to $80$ at $h=0.1$ changes it by less than $7.3\times10^{-7}$. These are targeted checks rather than uniform continuum error bounds. The solutions have forced-equation relative residuals below $10^{-8}$ and positive $L_+$ factorizations. On halving the grid spacing, the central transfer changes by at most $2.0\times10^{-5}$ relative, and increasing $R_{\rm box}$ from 60 to 80 at $h=0.1$ changes it by less than $4.0\times10^{-12}$. Only the two reference curves in Fig.~\ref{ext-fig:tidal} establish the illustrated radial sign and shape.

\section{Additional convergence and limiting-regime checks}

The computed products $\kappa_c\beta\simeq141$, $222$, and $273.2$ at $\beta=1$,
$3$, and $8$ are still changing, so they identify the scaling variable but do
not determine $\gamma_c$. The numerical continuation to $\beta=8$ gives
$\kappa_c=34.153\pm0.002$ after resolution and domain checks. This is
consistent with the scaling reduction, but not yet close enough to an
asymptotic limit to determine a universal constant $\gamma_c$.

Because the binding gap $\Delta=-\hat\mu-\hat\omega$ is
often much smaller than $\hat\omega$, a frequency can appear converged while
the spatial extent of the state still depends on $R_{\rm box}$. For $\kappa=0$ and
$10$ at $\beta=0.2$, the first three $\ell=4$ levels, tested from $R_{\rm box}=60$ to
$240$, reproduce the Coulomb threshold $\hat\omega_{n_r}+0.72/n^2$ (here the angular index $\ell=4$ is suppressed) with relative
spread below $7\times10^{-7}$; at $\kappa=100$ and $300$ the contact-shifted
ladder is not described to that accuracy. The approximate exterior spectrum in Eq.~\eqref{ext-eq:coulomb} is not
used to select collective modes, and none of the main results depend on these
states.

\section{Parameter sensitivity and scope of the spectrum}
The local parameter sensitivity of the frequency ratio used in Sec.~\ref{ext-sec:scales} of the main article is as follows.

An observational inference would require more than one frequency ratio if both $\kappa$ and $\beta$ are unknown. In the calculated region $250\leq\kappa\leq350$, $0\leq\beta\leq0.2$, finite differences give $|\partial_\kappa R_{\rm QM}|\simeq(3.08$--$4.46)\times10^{-4}$ and $|\partial_\beta R_{\rm QM}|\simeq0.109$--$0.234$. A hypothetical one-percent measurement of $R_{\rm QM}$, with $\beta$ independently known, translates into about $8$--$10\%$ precision on $\kappa$ locally (evaluated at the cell midpoints $\kappa=275$ and $325$). At fixed $\kappa$ the inferred uncertainty instead is $\sigma_\beta\simeq0.043$--$0.092$, comparable to the benchmark crossing mass ratio. Denoting these derivatives by $R_\kappa,R_\beta$, the local degeneracy direction $d\kappa/d\beta=-R_\beta/R_\kappa$ ranges from about $-546$ to $-331$. These are theoretical parameter sensitivities, not achievable instrumental errors.

At $\kappa=300$ and $\beta=0,0.2$, the larger internal-mode frequency is below two-fifths of the continuum threshold $-\hat\mu$. The weak-pinning calculations test the leading slope; the finite-pinning ratios test the strict upper bound. The main-text positive squared frequencies refer to the sampled low angular sectors and do not establish global nonlinear stability.

\section{Published benchmarks}

The isolated noninteracting core offers a check on the common role of wave dispersion and self-gravity, without the complication of compression by the BH. An analytic check is furnished by the isolated-core monopole and quadrupole sum rules of Giovanazzi \emph{et al.}~\cite{Giovanazzi2001}.
At $\kappa=\beta=0$, our central density is
$\rho_{\rm c}=0.00439983$, giving the dimensionless gravitational
plasma frequency $\hat\omega_p=\sqrt{4\pi\rho_{\rm c}}=0.235138$.
The corresponding BdG frequencies, $\hat\omega_M=0.068257$ and
$\hat\omega_Q=0.105737$, are $0.2903\hat\omega_p$ and
$0.4497\hat\omega_p$. Both are below the published sum-rule values
$0.3022\hat\omega_p$ and $0.5057\hat\omega_p$, as the variational
principle requires. The earlier sum rules constrain the individual
frequencies, not the exact frequency ordering.

In the limit $\beta=\kappa=0$, we reproduce all fourteen
nonzero entries of Table~1 of Ref.~\cite{Chan2023} within its printed rounding,
across several angular sectors and radial levels. The core masses and
eigenvalues tabulated in Ref.~\cite{Davies2020} are reproduced to about
$10^{-4}$, except for one mass entry in Table~A1. Direct collocation in their units at $\hat\alpha=3.98\times10^{-4}$ gives $\hat\gamma_0=0.64908173$ and $\hat M=2.061058$, compared with $0.649082$ and $2.0504$. The latter mass also appears in their Table~A2 at $\hat\alpha=3.98\times10^{-3}$, for which we obtain $2.050448$. This suggests a transcription error in Table~A1, rather than a discrepancy in the equilibrium equations.
For the isolated repulsive soliton of Ref.~\cite{Salasnich2025}, $N_*=100$ corresponds to $\kappa=N_*^2/(4\pi)$ and $\mu_{\rm SY}=(\kappa/4\pi)\hat\mu$. Adaptive collocation and Richardson extrapolation give $\mu_{\rm SY}=-2.2147943$. A separate collocation calculation directly in the units and equations of that reference gives $-2.2147942885$, stable under domain and tolerance refinement, versus their reported $-2.2172$. The difference is not explained by the unit conversion; its origin in the earlier numerical calculation cannot be established without its records. Neither discrepant published entry is used as a precision benchmark. Details of the direct calculations are given in the Numerical Verification Note.

The trial-profile checks of the self-consistent BdG spectra in Ref.~\cite{Chaika2026} offer an analytical comparison. In its point-mass limit, let $A$ denote their interaction coefficient, $M_{DM}$ their dark-matter core mass and $M_b$ their central baryonic mass, all in their scaled units. The combinations $AM_{DM}^2$ and $M_b/M_{DM}$ correspond to $\kappa/(4\pi)$ and $\beta$. Their Appendix A breathing estimates in the
point-mass limit follow from Eq.~\eqref{ext-eq:wM}: with trial radius $R$ in core units, equilibrium radius $R_0$, and dimensionless profile factor $C$, one has $a=R_0/R$ and $I=C R_0^2$, where $C=3/2$ (Gaussian) or $3$ (hydrogen-like),
stationarity gives $\left.\partial_R^2 E\right|_{R=R_0}/C=E''(1)/I$.
At fixed $T$ and $I$ attraction reduces the trial stiffness whereas repulsion
raises it. Their Eq.~(8) for a rigid dipole agrees with the right-hand side of
Eq.~\eqref{ext-eq:dbound}; the upper-bound derivation is the additional result here. Fig.~5 of Ref.~\cite{Chaika2026} shows the monopole and
dipole at $\beta=0.25$, including repulsion; their empirical fixed-$n$
ordering does not test our crossing, since in their shell classification $n=1+n_r+\ell$ (using our radial-index notation),
the first physical breathing mode $(n_r,\ell)=(1,0)$ excludes the monopole phase zero mode, whereas the fundamental quadrupole has $(n_r,\ell)=(0,2)$. They belong to different $n$ shells.

For a numerical comparison, the reference mass in Figs.~3--7 of Ref.~\cite{Chaika2026} is the core mass, so their frequencies equal $\hat\omega$ in our units. At $\beta=0.25$ a separate finite-difference implementation of the equilibrium and full BdG equations ($h=0.05$, $R_{\rm box}=60$) reproduces their Fig.~5 (Supplemental Table~\ref{tab:chaika}). We extract the numerical markers from the PDF vector coordinates, calibrating the linear and logarithmic axes separately. All ten nominal relative differences are below $10^{-4}$. This figure-based agreement is subject to finite-grid and extraction errors; it tests the monopole and pinned dipole spectra, not the crossing or tidal response.

\begin{table}[htbp]
\caption{Figure-based fixed-point-mass cross-check at $\beta=0.25$. The interaction variable $x_{\rm C}=AM_{DM}^2=\kappa/(4\pi)$ follows Ref.~\cite{Chaika2026}. Reference frequencies extracted by us from Fig.~5 of Ref.~\cite{Chaika2026}, rather than supplied as numerical data by those authors; displayed digits permit comparison and do not imply the same accuracy. The last column is our rigid dipole estimate evaluated on the numerical equilibrium.}
\label{tab:chaika}
\centering\small
\begin{tabular}{rccccc}
\toprule
 & \multicolumn{2}{c}{$\hat\omega_M$} & \multicolumn{2}{c}{$\hat\omega_{\rm d}$} & $\hat\omega_{{\rm d},\rm rigid}$\\
$x_{\rm C}$ & Ref.~\cite{Chaika2026} & Here & Ref.~\cite{Chaika2026} & Here & Here\\
\midrule
0  &0.186222&0.186213&0.135034&0.135028&0.193597\\
1  &0.133657&0.133653&0.085654&0.085657&0.129214\\
4  &0.084200&0.084198&0.047813&0.047812&0.077761\\
8  &0.061366&0.061361&0.032566&0.032565&0.056046\\
24 &0.034068&0.034068&0.016277&0.016278&0.031512\\
\bottomrule
\end{tabular}
\end{table}

At these points internal deformation lowers the dipole frequency by approximately $30$--$48\%$ relative to the rigid estimate, consistent with Eq.~\eqref{ext-eq:dbound}. The last column uses the self-consistent central density. At $x_{\rm C}=0,24$ ($\kappa=0,96\pi\simeq302$), the squared ratios to the rigid estimate are $0.486,0.267$, consistent with the trends in Table~\ref{ext-tab:dipbound} as $\beta$ increases from $0.2$ to $1$.